\documentclass[aps,prl,twocolumn,superscriptaddress,floatfix,citeautoscript,hyperref=pdftex]{revtex4-1}
\usepackage{subcaption}
\usepackage{graphicx}
\usepackage{dcolumn}
\usepackage{bm}
\usepackage{color}
\usepackage{amsmath}
\usepackage{amssymb}
\usepackage{multirow}
\usepackage{makecell}
\usepackage{ulem}
\newcommand {\beq} {\begin{equation}}
\newcommand {\eeq} {\end{equation}}
\newcommand {\bqa} {\begin{eqnarray}}
\newcommand {\eqa} {\end{eqnarray}}

\usepackage[colorlinks=true]{hyperref}

\newcommand{\braket}[3]{\langle #1 | #2 | #3 \rangle}
\newcommand{\bk}{\mathbf{k}}
\newcommand{\bra}[1]{\langle #1 |}
\newcommand{\ket}[1]{| #1 \rangle}

\DeclareCaptionJustification{fulljustify}{\justifying}
\graphicspath{ {./kuvat/} }
\usepackage{float}
\usepackage{ragged2e}

\begin{document}
\let\origaddcontentsline\addcontentsline
\renewcommand{\addcontentsline}[3]{}
\title{Plasmons and quantum geometry in superconducting flat-band systems}

\author{Sofia K.~Pöntys}
\affiliation{Department of Applied Physics, Aalto University School of Science, FI-00076 Aalto, Finland}

\author{Anushree Datta}
\affiliation{Department of Applied Physics, Aalto University School of Science, FI-00076 Aalto, Finland}

\author{Andrew J.~Millis}
\email{amillis@flatironinstitute.org}
\affiliation{Department of Physics, Columbia University, New York, NY, USA}
\affiliation{Center for Computational Quantum Physics, Flatiron Institute, New York, NY, USA}

\author{Päivi Törmä}
\email{paivi.torma@aalto.fi}
\affiliation{Department of Applied Physics, Aalto University School of Science, FI-00076 Aalto, Finland}

\begin{abstract}

We present a gauge-invariant and f-sum-rule-consistent theory of plasmons in the superconducting state of two-dimensional flat bands within the mean-field approximation. In this case, gapless plasmons are absent in the non-superconducting state but occur in the superconducting state for reasons related to the quantum geometric enhancement of the superfluid stiffness. Our approach uses the full current-current response function, retaining the full momentum dependence of wave-function overlaps and the vector-potential dependence of the pairing field and capturing internal collective contributions to the response. We consider the staggered-Lieb, Lieb, dice, kagome, and Tasaki decorated square lattices as examples of isolated flat bands, flat bands linearly crossed by dispersing bands, and quadratically touching flat bands. We investigate the plasmon dispersion and other features of the electron energy loss spectrum over a range of frequencies both lesser and greater than the pair-breaking gap. In the isolated flat-band case, we find lossless plasmons in the superconducting state whose spectral weight is governed by the quantum metric but whose dispersion is significantly flattened relative to the naive expectation from the superfluid stiffness. For non-isolated flat bands, we find both lossless and damped plasmons supported by quantum geometry.

\end{abstract}

\maketitle

In a two-dimensional (2D) system with long-range Coulomb interactions, the plasmon -- a collective charge-density oscillation -- has a $\sqrt{q}$ dispersion with frequency determined by the intraband Drude weight (charge stiffness) $D$ via $\omega \propto \sqrt{D q}$. Plasmons and related effects are observed in two-dimensional narrow-band systems. For example, the narrow but non-zero width bands of moiré systems exhibit rich optical responses~\cite{Yang2022,Li2024,Calderon2020,Calderon2025,Margetis2024} and can support undamped intraband and interband plasmon modes~\cite{Lewandowski2019,Kuang2021,Stauber2016,Novelli2020,Chakraborty2022}. A collective plasmon mode in normal-state twisted bilayer graphene (TBG) was observed near charge neutrality~\cite{Hesp2021}. Plasmon properties may also have a role in the superconducting pairing in magic-angle TBG~\cite{Sharma2020, Lewandowski2021, Cea2021}. As bands become flatter and electron dispersion decreases, standard theory predicts that charge stiffness decreases and in the strict flat-band limit vanishes completely if the chemical potential lies in the flat band. 

However, the remarkable fact that quantum geometry can produce a non-vanishing superfluid weight (SFW) (superfluid stiffness) even in a flat band ~\cite{Peotta2015,Peotta2025, Julku2016, Liang2017,Kolar2026, HerzogArbeitman2022, Jiang2024,Tam2024, Xie2020, Julku2020,Hu2019, Jiang2025, Datta2026} suggests that the superconducting state of a flat-band system may host plasmons, even if there are no low energy plasmons in the normal state, since the spectral weight of longitudinal collective modes in a superconductor is connected to the SFW via optical sum rules~\cite{Ferrell58,tinkham_1959,Anderson1963,Verma2021,Ahn2021}. Indeed, in addition to its effect on the superfluid stiffness, quantum geometry also affects optical sum rules and conductivity~\cite{Verma2021, Verma2025,Mao2024, Komissarov2024, Iskin2025,Carmichael2026}, coherence length~\cite{ChenGL2024,ChenCoherenceL2025}, plasmon-mediated superconductivity~\cite{Park2026}, and neutral collective modes~\cite{Iskin2020, Liu2026}.

\begin{figure}[htbp] \centering{
\includegraphics[scale=0.55]{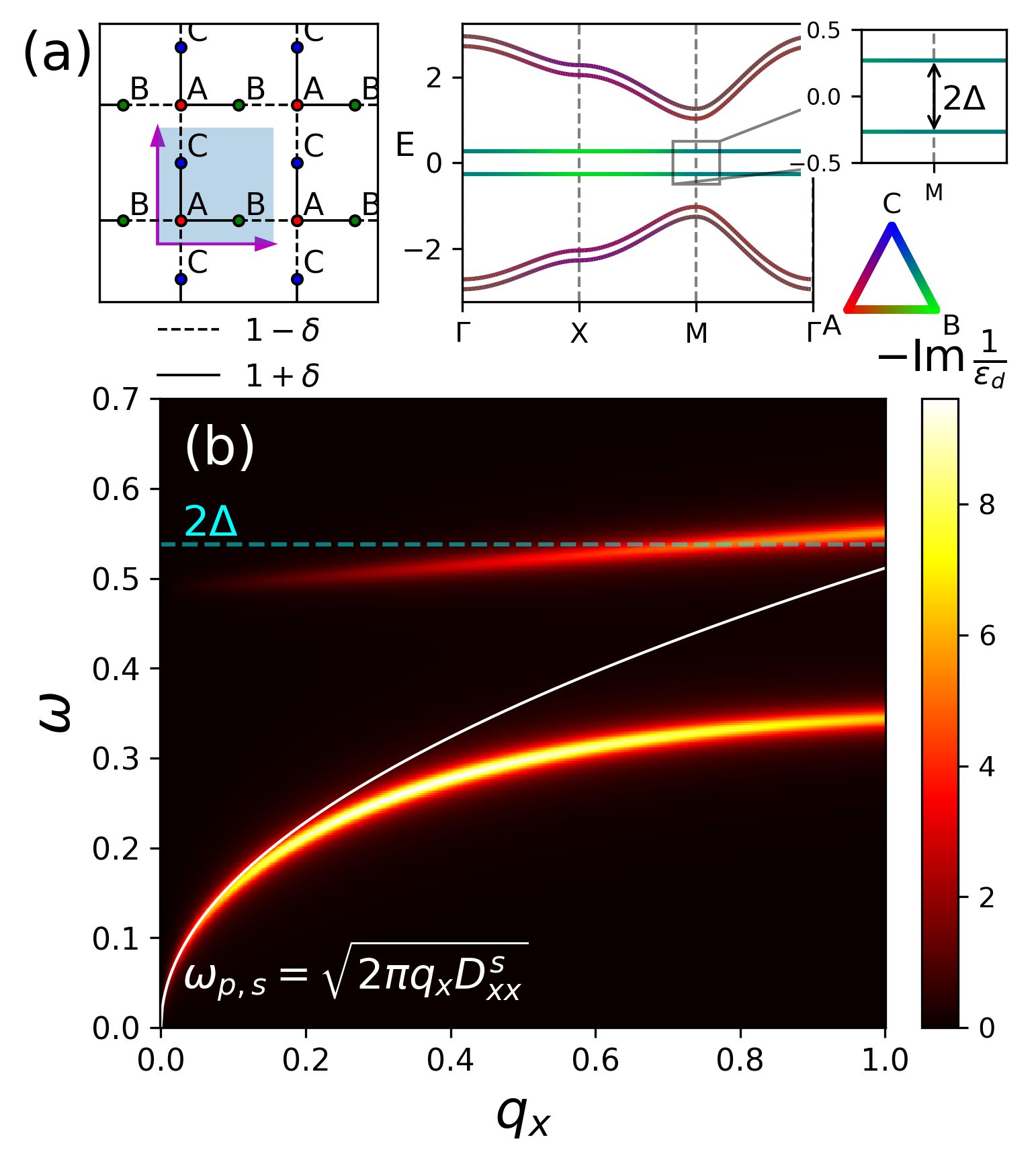}}
\caption{(\textbf{a}) Lieb lattice with staggered hopping amplitudes (here $\delta=0.4$), and the associated Lieb lattice superconducting-state quasiparticle band structure. The energy gap between the particle and hole flat bands defines the pair-breaking continuum edge $\omega=2\Delta$. The color coding refers to the orbitals. (\textbf{b}) The respective loss function $-\mathrm{Im}\left[{1}/{\varepsilon_d(\mathbf{q},\omega)}\right]$ shows a plasmon in the superconducting state within the gap-protected region $\omega<2\Delta$ and a second branch around $\omega=2\Delta$, both enabled by quantum geometry. Here $D_{xx}^s$ is the SFW in the $x$-direction and $q_x$ is given in units of the inverse lattice constant $a=1$. We use a broadening $\eta=0.01$.}
\label{fig: 1st loss}
\end{figure}

In this Letter, we investigate plasmons in flat bands of both normal and superconducting states of multiorbital 2D systems with non-negligible quantum geometry. We first consider the case of a flat band isolated from other bands, as realized in a Lieb lattice with a staggered sublattice potential. Then, to provide insight into materials in which (nearly) flat bands are close in energy to other bands or degenerate with them at certain points in momentum space
~\cite{Cao2018,Andrei2020,Balents2020,Andrei2021,Kennes2021,Zhou2021,Jiang2026,Bernevig2024}, we study the Lieb and dice (linear band-touching) as well as kagome and Tasaki (quadratic band-touching) lattices~\footnote{For brevity, the Tasaki decorated square lattice is called the Tasaki lattice.}.  While indeed no intraband plasmons exist in the normal state, we find them in the superconducting state due to finite quantum geometry, and we examine the frequency and momentum dependence of the density fluctuation spectrum.

Our main results are highlighted in Fig.~\ref{fig: 1st loss}, which shows the density fluctuation spectrum of the isolated flat-band Lieb lattice as an example. At very long wavelengths and low energies, we observe a plasmon branch with $\sqrt{q}$ dispersion fixed in the usual way by the superfluid stiffness. However, as the momentum is increased, the plasmon dispersion markedly flattens, remaining always below the $\omega=2\Delta$ line that marks the pair-breaking onset and, in a loose sense, delineates the upper frequency bound of the superconducting physics. Furthermore, a feature near the flat-band pair-breaking energy appears, which we show is related to the phase response of the pairing field, in particular to "Leggett" modes rising from oscillations of the phase difference between different components of the order parameter. In the rest of this paper we analyse the isolated flat-band results in more detail and extend the analysis to non-isolated flat-band systems, finding a plasmon that can extend (albeit with damping) into the pair-breaking continuum $(\omega>2\Delta)$, as well as pair-breaking and interband transitions.

{\it Theoretical framework:} Each of the lattices studied here is defined by a tight-binding model that in the non-superconducting state yields two dispersing bands and one or two flat bands (FB). We introduce superconductivity by adding a site-local attractive interaction $U<0$ (same on all sites) and making the usual mean-field approximation (see Supplemental  Material (SM)~\cite{supplemental} Sec.~\ref{appendix: model} for details). 
In the superconducting state we have six Bogoliubov-deGennes (BdG) bands, two (or four) flat and four dispersing. We label the two flat BdG bands
as $E_{0,\pm}$, and we order the four remaining BdG bands by their distance from zero energy, so that $|E_{1,\pm}(\mathbf k)|\leq |E_{2,\pm}(\mathbf k)|$.
We impose periodic boundary conditions and set $\hbar = c=e =k_B=1$, using the hopping $t=1$ as the unit of energy. 

Plasmons with dispersion $\omega=\omega_p(q)$ are identified~\cite{Mahan2000} as the zeros of the dielectric function defined by 
\begin{align}
    \varepsilon_d(\mathbf{q},\omega) = 1-v_q\frac{q_\mu q_\nu K_{\mu \nu}(\mathbf{q}, \omega) }{(\omega+i\eta)^2},\label{eq:_dielec_func_1}
\end{align}
where $v_q = \frac{2\pi}{|q|}$ is the unscreened bare 2D Coulomb interaction, with a unit background dielectric constant and no gate screening, $\eta$ is a 
small broadening 
and $K_{\mu \nu}(\mathbf{q}, \omega)$ is the full longitudinal current-current correlation function including the effects of the short-ranged pairing interaction and the quantum geometric effects on the matrix elements, calculated directly from the Kubo formula within linear response theory 
(see SM~\cite{supplemental} 
Sec.~\ref{appendix: pair-breakings in fb} and Sec.~\ref{appendix: ccrf s} for details). Throughout, we retain the dependence of the order parameters on the vector potential in $K_{\mu\nu}(\mathbf{q},\omega)$, which is required for gauge invariance~\cite{Huhtinen2022} and f-sum-rule consistency. We take the displacement field $\mathbf{q}$ along $x$ only, i.e., $q_y=0$. Unless otherwise stated, all results are in the zero-temperature limit.

In this formalism the SFW is given by $[D_s|_{\mu\nu} =-\lim_{\mathbf{q}_\perp \rightarrow0}K_{\mu\nu}(q_\parallel=0,\mathbf{q}_\perp,\omega=0)$~\cite{Scalapino1993}, and is seen to describe the plasmon dispersion in the long-wavelength limit. 
As the wavelength is decreased, the plasmon deviates from the long-wavelength expression; to discuss the deviation, we denote the squared plasmon frequency obtained by retaining only the SFW contribution as $\omega_{p,s}^2$ and the full squared plasma frequency at general $q$ as  $\omega_{p,c}^2$.   

{\it{Isolated flat band in normal and superconducting states.--}} We consider a Lieb lattice with alternating hoppings as shown in panel (a) of Fig.~\ref{fig: 1st loss} to investigate the plasmonic excitations of an isolated flat band. The staggered hopping amplitudes open a band gap between the flat and dispersive bands of the Lieb lattice. The staggering alternation in A-B and A-C hopping amplitudes is controlled by the parameter $\delta \in [0,1]$, and the kinetic Hamiltonian is 
\begin{align}
    H_{0,\mathrm{Lieb}} = -2\begin{pmatrix}
        0&a_{\mathbf{k}}& b_{\mathbf{k}} \\
        a^*_{\mathbf{k}} & 0 & 0 \\
        b^*_{\mathbf{k}} & 0 &0
    \end{pmatrix}.
    \label{eq: lieb kinetic hamiltonian}
\end{align}
Here, $a_{\mathbf{k}}= \cos\frac{k_x}{2}+i\delta\sin\frac{k_x}{2}$ and $b_{\mathbf{k}}= \cos\frac{k_y}{2}+i\delta\sin\frac{k_y}{2}$.  The flat band is separated from the dispersive bands by a band gap $E_{\mathrm{gap}}=\sqrt{8}\delta$.  We assume $|U| < E_{\mathrm{gap}}$, so that pairing involving the higher bands is minimal. The chemical potential $\mu=0$ is set to give a half-filled flat band.  
  
\begin{figure}[htbp]
    \centering
    \includegraphics[width=1\linewidth]{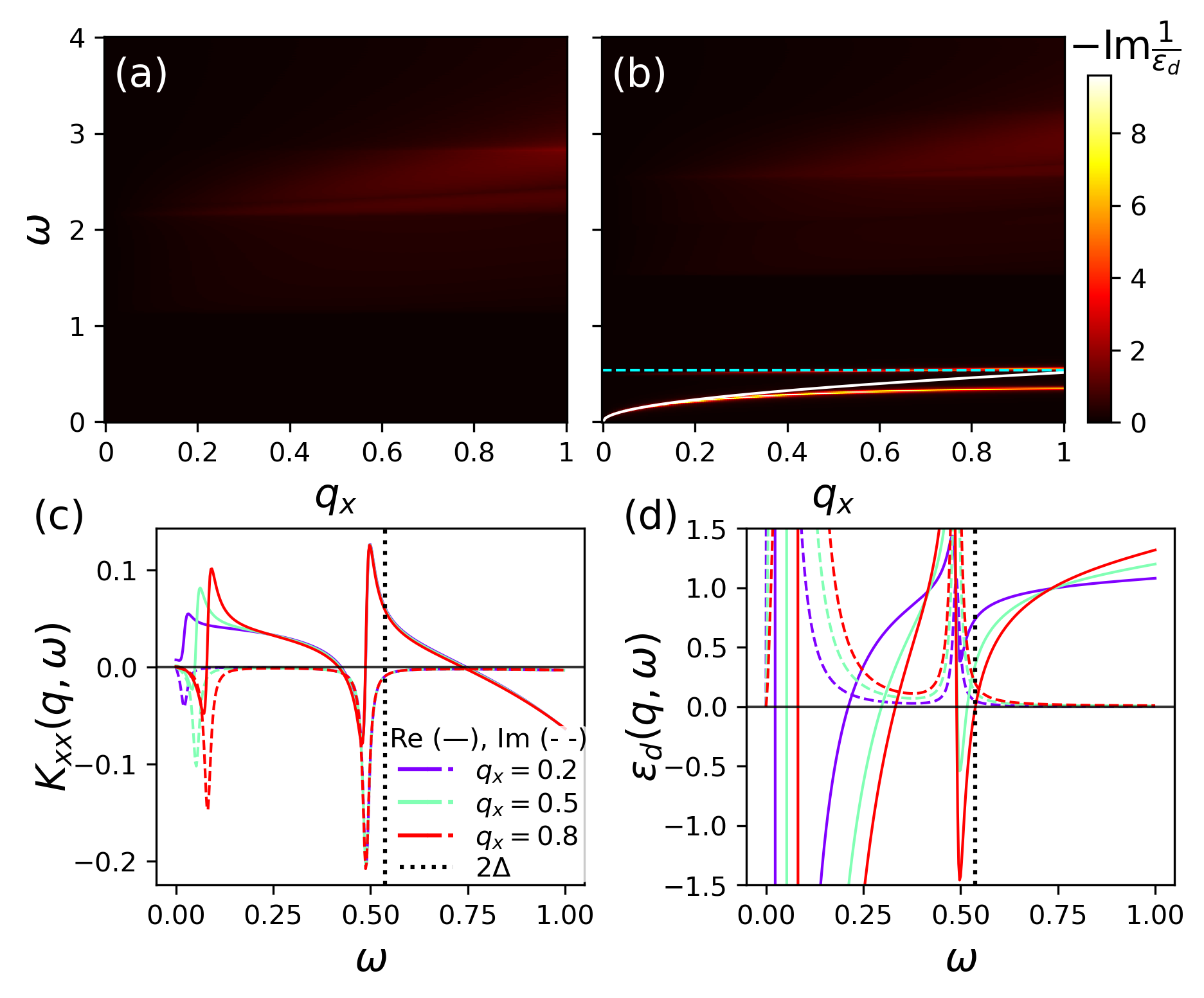}
    \caption{Loss functions $-\mathrm{Im}(1/\varepsilon_d)$ in the non-interacting state (\textbf{a}) and in the superconducting state at $|U|=1$ (\textbf{b}) in the staggered Lieb lattice with $\delta =0.4$.
    The white curve denotes $\omega_{p,s}=\sqrt{2\pi q_x D^s_{xx}}$, and the dashed blue line in (\textbf{b}) marks the pair breaking threshold $\omega=2\Delta\approx0.54$ shown in Fig.~\ref{fig: 1st loss}(b). The current-current response function $K_{xx}(q,\omega)$ and the dielectric function $\varepsilon_d(q,\omega)$ are shown at $|U|=1$ in (\textbf{c}) and (\textbf{d}), respectively.}
    \label{fig: lieb band gap}
\end{figure}

Fig.~\ref{fig: lieb band gap} shows the loss function given in Fig.~\ref{fig: 1st loss}  over a wider frequency range, and in both normal (a) and superconducting (b) states. The non-superconducting state loss function does not show any plasmon branch because the flat band has a vanishing Fermi velocity, but does show a diffuse feature associated with interband transitions with the largest contribution coming from  interband transitions involving states close to the van Hove singularity (vHs) and the $\Gamma$ point, with a large density of states (DOS). The superconducting state loss function  shows a weaker interband transition, a distinct plasmon mode and a near gap edge feature at $\omega\approx 2\Delta$ that becomes more pronounced at higher $q$. 

Changes in the distribution of loss function spectral weight  between the normal and superconducting states may be understood from the generalized f-sum rule~\cite{Pines1966}
\begin{align}
     \int_0^{\infty}d\omega \omega \mathrm{Im}\left[\frac{1}{\varepsilon_d(\mathbf{q},\omega)}\right] = -\frac{\pi}{2} v_q q_\mu q_\nu K_{\mu\nu,\text{dia}} . \label{eq: f sum rule}
\end{align}
In the non-superconducting state, there is only interband spectral weight, residing at high energies. Because the geometric SFW is itself built from the interband matrix elements of the current operator, entering the superconducting state reorganizes this weight. Part of the optical weight associated with the high-energy interband transitions is shifted into the geometric contribution of the SFW~\cite{Ahn2021, Verma2021} and appears in the plasmon; another part appears in the $\omega\approx 2\Delta$ feature.

Even for large $q$, the plasmon branch remains well below the expected dispersion $\omega_{p,s}^2$ obtained from the SFW. To understand this result it is helpful to express the total current-current response function in terms of the SFW as $K_{\mu\nu}(\mathbf{q},\omega) = D^s_{\mu\nu} + K_{\mu\nu,\mathrm{para}}(\mathbf{q},\omega) -  K_{\mu\nu,\mathrm{para}}(0)\equiv D^s_{\mu\nu} +\delta K_{\mu\nu}(\mathbf{q},\omega)$, and to rewrite the resulting plasmon frequency as $\omega_{p,c}^2 = 2\pi q (D^s_{\mu\nu}+\delta K_{\mu\nu}(\mathbf{q},\omega))$. We find that $\delta K_{\mu\nu}(\mathbf{q},\omega)<0$, and it becomes more negative as $q$ increases, indicating that the paramagnetic part of the current-current correlation function reduces the total response and pushes the plasmon branch below the SFW estimate: $\omega_{p,c}^2< \omega_{p,s}^2$. Because we find $\delta K$ is generically negative, a non-zero plasmon frequency requires a non-vanishing $D_S$, which means a non-vanishing minimal quantum metric.

Panel (c) shows real (solid) and imaginary (dashed) parts of the full current-current correlation function computed  for different momenta as described in SM~\cite{supplemental} Sec.~\ref{appendix: pair-breakings in fb} and Sec.~\ref{appendix: ccrf s} in the model with a pairing interaction $U$ but without the long-ranged Coulomb interaction. In the superconducting state the imaginary part may contain contributions from pair-breaking particle-hole excitations and from collective modes. Pair-breaking excitations at $\omega=2\Delta$ do not contribute to the current-current correlation function because at $\omega=2\Delta$ the Bogoliubov quasiparticles are equally weighted (hence charge neutral)  combinations of particle and hole thus the only contributions to $\mathrm{Im}K_{xx}(q,\omega)$ at $\omega \lesssim 2\Delta$ are from collective modes. The low-frequency $\omega\lesssim 0.1$ peaks correspond to the Anderson-Bogoliubov phase mode, which originates from the global order parameter phase fluctuation. The peaks near $\omega=2\Delta$ are a "Leggett" mode arising from changes in the relative phase of the order parameter on different sublattices~\cite{Kamatani2022,Nagashima2024,Virtanen2026}. This mode is generically present but depends on orbital positions and disappears for positions corresponding to the minimal quantum metric where the order parameter phase is canceled by the Peierls phase in the long-wavelength limit~\cite{Huhtinen2022}. As will be seen this contribution is crucially dependent on the quantum geometry. Panel (d) shows how the structures in $\mathrm{Re} K_{xx}(q,\omega)$, combined with the long-ranged Coulomb interactions, give two  structures in the loss function: the plasmon, from the global phase fluctuation~\cite{Anderson1963} and the $\omega\approx 2\Delta$ structure arising from the Leggett mode (See SM~\cite{supplemental}, Sec.~\ref{appendix: pair-breakings in fb}).

\begin{figure}[htbp]
\includegraphics[scale=0.5]{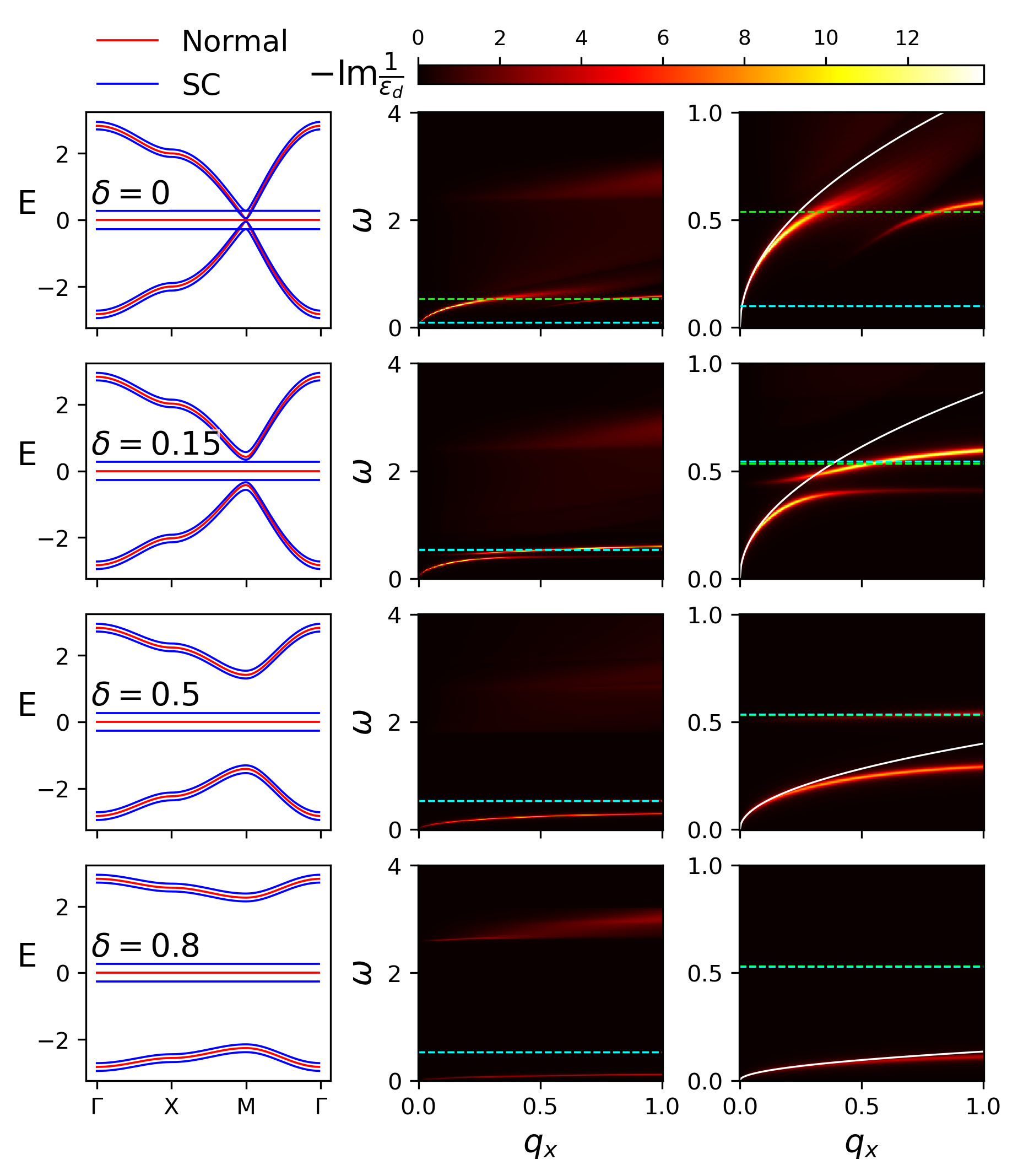}
\caption {In the first column, the Lieb lattice band structures in the normal state (red) and in the superconducting state (blue) are shown. The second and third columns show loss functions $-\mathrm{Im}(1/\varepsilon_d(q_x,\omega))$ at $|U|=1$ for $\omega \in [0,4]$, and its zoomed-in version $\omega \in [0,1]$, are presented, respectively. The rows correspond to the increased staggering $\delta$. The white curve marks $\omega_{p,s}=\sqrt{2\pi q_x D^s_{xx}}$. The dashed blue line gives $\omega=2\Delta$, and for each $\delta=0,0.15, 0.5,0.8$ the values are $\omega= 0.1,0.55,0.54,0.53$, respectively. The dashed green lines indicate $\omega=2\Delta_{\mathrm{FB}}$.}
\label{fig: lieb evo}
\end{figure}

Figure~\ref{fig: lieb evo} examines the effect of changing the staggering parameter $\delta$ in the Lieb lattice. For a very large staggering parameter the quantum metric is close to its minimal value; the plasmon is very soft, remaining always below the pair-breaking threshold and well approximated by the $\omega_{p,s}$ obtained from the zero-frequency stiffness. Similarly, the pair-breaking excitations are absent, and the higher-frequency interband plasmons are more visible. Decreasing $\delta$ increases the quantum metric, increasing the low-frequency $\omega_{p,s}$ and also leading at larger $q_x$ to deviations from the simple square-root dispersion and to the appearance of the second mode at $\omega\approx 2\Delta$.  

{\it{Linear and quadratic band touching.--}} We now turn to models with different relations between flat and dispersing bands. In the non-superconducting state of the Lieb lattice, a flat band at energy $\varepsilon=0$ intersects the Dirac point of two linearly crossing bands; in the dice lattice multiple crossing points occur; in the kagome case a flat band quadratically touches the maximum of a pair of bands and in the Tasaki case two flat bands occur, one at a high energy separated from all other bands and one touching the multiple valence band maxima of a single dispersive band. 
The superconducting state BdG band structures and orbital compositions for these lattices are shown in Fig.~\ref{fig: hs bands all}.  More information about the bands and orbital compositions is given in~\cite{supplemental} Sec.~\ref{appendix: lattice matrices}. 
In each system, the minimum energy required for the first pair-breaking, $\omega = 2\Delta$, corresponds to the band gap between the dispersive bands $E_{1,\pm}$, so that unlike the isolated band case, the pair-breaking continuum is spread over a range of frequencies.  Fig.~\ref{fig: hs bands all} also shows the bands shifted by a momentum $q_x$; we see that especially in the Lieb lattice there is a substantial dependence of the pair-breaking threshold on the momentum transfer $q$.

In the Lieb and dice lattices (Fig.~\ref{fig: hs bands all} (a-b)), the smallest gap is between the two dispersive bands, with the flat-dispersive and flat-flat band transitions occurring only at higher energy. 
In the kagome lattice (Fig.~\ref{fig: hs bands all} (c)), 
the onset for the dispersive-flat interband transition occurs at the same energy as the pair-breaking continuum edge. The Tasaki lattice (Fig.~\ref{fig: hs bands all} (d)) combines features of both: as in Lieb and dice, the flat-band states are localized on orbitals $B$ and $C$ with pairing on each sublattice, but it lacks chiral symmetry and, like kagome, exhibits a quartic band touching. The onset for the dispersive-flat interband transition is at $\omega\approx 0.57$.

\begin{figure}[htbp]
\centering{
\includegraphics[scale=0.5]{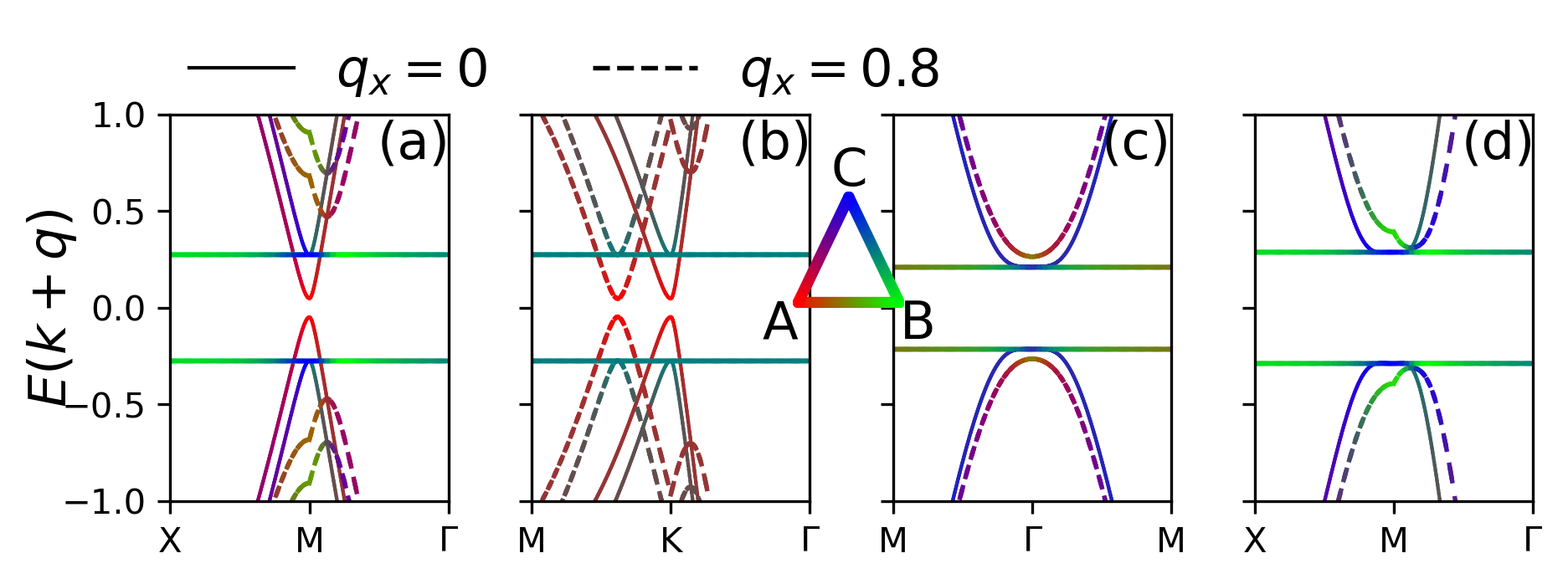}}
\caption{(\textbf{a}) Lieb, (\textbf{b}) dice, (\textbf{c}) kagome, and (\textbf{d}) Tasaki lattice quasiparticle band structures around the BdG flat-band energies at $q_x=0$ (solid line) and $q_x=0.8$ (dashed line). 
In the kagome and Tasaki lattices, the outermost particle-hole band pair $E_{2,\pm}$ is at higher energies and is 
not visible here. The color coding refers to the orbitals. 
}
\label{fig: hs bands all}
\end{figure}

\begin{figure}[htbp]
\centering{
\includegraphics[scale=0.35]{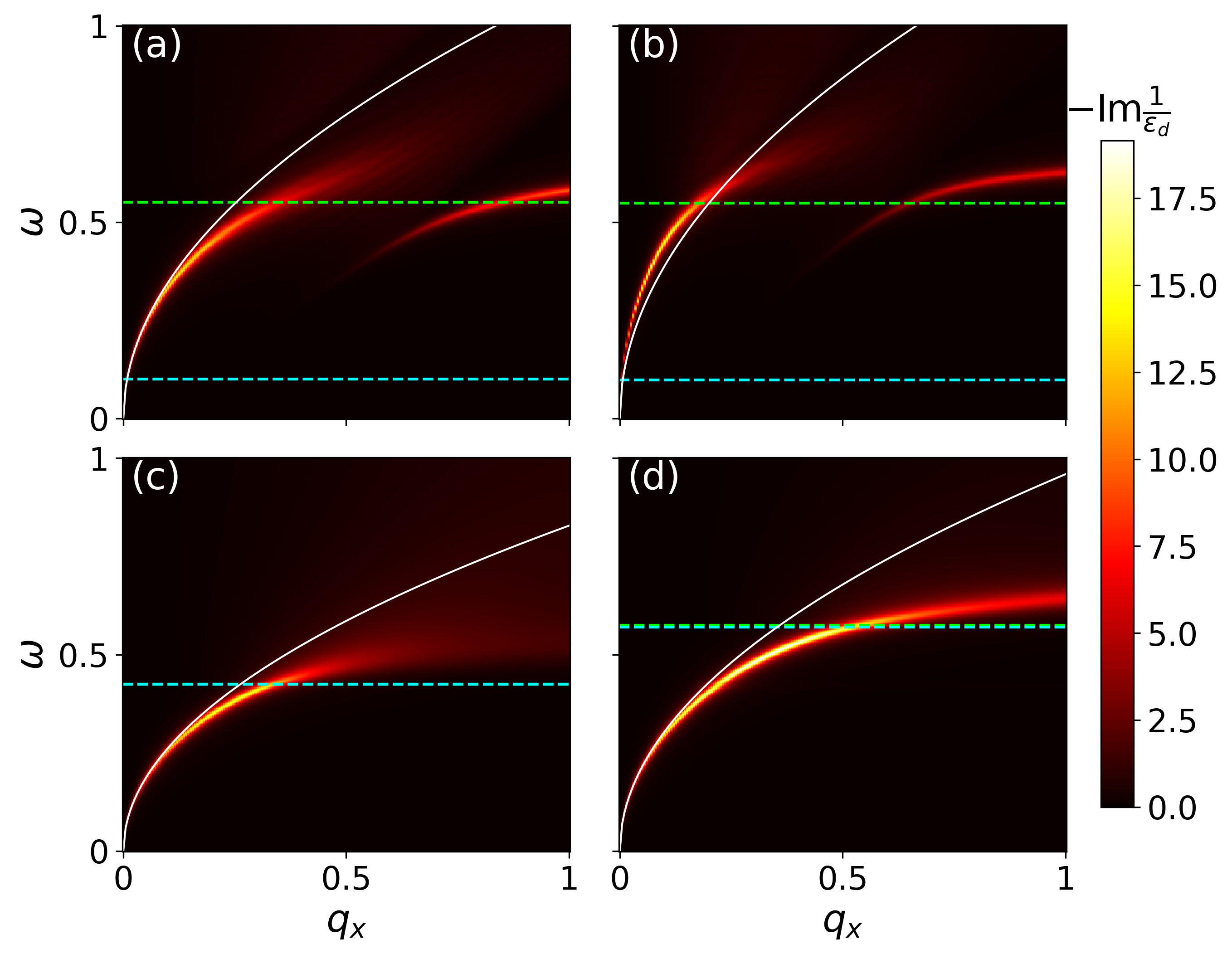}}
\caption{(\textbf{a}) Lieb, (\textbf{b}) dice, (\textbf{c}) kagome, and (\textbf{d}) Tasaki lattice loss functions. The green dashed line corresponds to the energy gap between the respective flat bands $\omega = 2\Delta_{\mathrm{FB}}$, the dashed blue line is the upper bound of the gap-protected region $\omega=2\Delta$, and the white curve denotes $\omega_{p,s}=\sqrt{2\pi q_x D^s_{xx}}$.}
\label{fig: all loss functions}
\end{figure}

The loss functions at $|U|=1$ are shown in Fig.~\ref{fig: all loss functions}. In Lieb, Fig.~\ref{fig: all loss functions}(a), and dice, Fig.~\ref{fig: all loss functions}(b), the plasmon changes from undamped to weakly damped as frequency is increased above $2\Delta_{min}$ (blue line), but the dispersion deviates from the lowest frequency limit only as $\omega_p$ approaches the flat band - flat band transition energy (green line).
At large $q_x$ values, we observe two 
branches. 

In the kagome [Fig.~\ref{fig: all loss functions}(c)] and Tasaki [Fig.~\ref{fig: all loss functions}(d)] lattices, inside the gap-protected region $\omega<2\Delta$, we see lossless plasmons with a dispersion given by the zero frequency superfluid stiffness, and as the frequency approaches the onset of particle-hole transitions the dispersion bends downward and, for $\omega>2\Delta$ there is an onset of damping, more severe in the kagome lattice, where the energies of the lowest Bogoliubov bands disperse more weakly along $k_x$ compared to the Tasaki lattice. The rapid onset of large damping at $\omega>2\Delta$ in the kagome case reflects the quadratic band touching and the associated nonzero density of states at the edge of the dispersive band. In the Tasaki lattice, the underlying sublattice structure results in less damping for the plasmon branch.
This shows that the momentum dependence of the orbital composition of the Bloch states, that is, the quantum geometry, can also significantly influence the pair-breaking continuum $\omega>2\Delta$ of a non-isolated flat-band system. 
In our flat-band systems, plasmons are observed only when both the superconducting gap and the quantum geometry are non-zero.

{\it{Conclusions.}}--
In this Letter we have investigated the origin and spectral properties of plasmons induced in two-dimensional flat-band systems by the combination of superconductivity and quantum geometry. The existence of a superconducting-state plasmon at lowest energy is consistent with quantum geometry providing a non-vanishing superfluid stiffness in flat-band systems. The behavior of plasmons at higher frequencies is interesting, in particular, because at frequencies greater than twice the superconducting gap a superconductor is in some sense similar to a normal metal and one may wonder if plasmons will exist at these frequencies. 
We examined several representative flat-band systems including the bipartite Lieb and dice lattices with linear band crossings or isolated flat bands, as well as kagome and Tasaki lattices with quadratic band touchings. 

In the isolated flat-band limit, we found that the squared plasmon frequency $\omega_{p,c}^2$ is proportional to the quantum metric; as the band gap to other bands increases, the quantum metric decreases and the plasmon is pushed to lower frequencies and loses spectral weight. If the quantum metric is larger than the ideal minimal value, the system can support a second collective branch around the pair-breaking continuum edge $\omega=2\Delta$, arising from a Leggett-type collective mode excited by the coupling of the orbital-dependent phase to external potentials. Its optical spectral weight is set by the quantum metric. This 
second branch around the pair-breaking continuum is a strictly multiorbital effect; thus observing both branches in an experiment would consolidate the role of quantum geometry. Furthermore, since the upper branch was shown to disappear when the orbital positions correspond to the minimal quantum metric, observing its absence in materials that match this condition~\cite{HerzogArbeitman2026} and presence in others could provide an experimental probe of the concept of the minimal quantum metric~\cite{Huhtinen2022}.

The case of non-isolated flat bands was first studied in the bipartite Lieb and dice lattices. Due to the sublattice structure, the region $\omega<2\Delta$ is set by the smaller sublattice and remains tiny. 
For $\omega>2\Delta$, we found plasmons that got damped away at high energies, dispersive pair-breakings, and interband transitions. In the linear band-touching models, the dispersive band pair-breaking continuum edge is well separated from the onset of dispersive-flat
interband transitions. Pair-breaking processes in the dispersive bands differ
from the dispersive-flat interband transitions: the optical spectral weight depends on the single-particle energies and is not set by the quantum metric. 
In the kagome and Tasaki lattices, inside $\omega<2\Delta$ we found sub-gap plasmons with zero loss that have a quantum geometric origin. This shows that an isolated flat band is not required to observe sub-gap plasmons.

\begin{figure}[htbp]
\centering{
\includegraphics[scale=0.35]{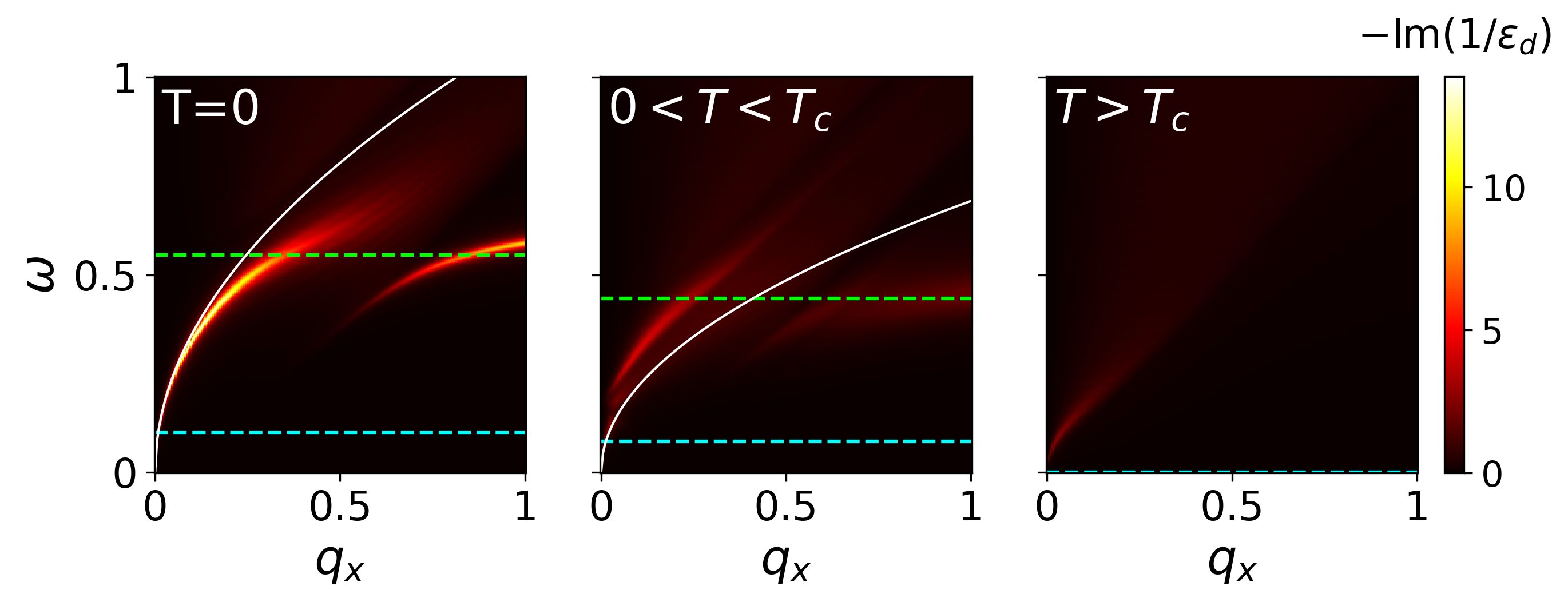}}
\caption{Lieb lattice loss functions at $T=0$, inside the SC regime $0<T<T_c$ with finite temperature $T=0.1$, and in the normal state $T>T_c$ at $T=0.2$. The white curve marks $\omega_{p,s}=\sqrt{2\pi q_x D^s_{xx}}$ and the dashed blue line gives $\omega=2\Delta$. The dashed green line gives $\omega=2\Delta_{\mathrm{FB}}$. See the SM~\cite{supplemental} Sec.~\ref{appendix: finite T} for finite temperature behavior of the other studied lattices. }
\label{fig: conclusions finite T lieb}
\end{figure}

The plasmon was found to exist in a $T=0$ calculation. The behavior as the temperature is raised provides direct experimental signature of the quantum-geometry-enabled flat-band plasmons, which as shown in Fig.~\ref{fig: conclusions finite T lieb} vanish as the temperature is increased.

{\it{Acknowledgments.}}--- We thank Kryštof Kolář, Eeli Lamponen, Daniel Muñoz-Segovia, and Pauli Virtanen for useful discussion. 
We acknowledge the financial support of the Research Council of Finland through the Finnish Quantum Flagship project 358877 Aalto. 
This work was supported by a collaboration between the Kavli Foundation, Klaus Tschira Stiftung, and Kevin Wells, and by the Jane and Aatos Erkko Foundation, the Keele Foundation, and the Magnus Ehrnrooth Foundation, as part of the SuperC collaboration, and
by a grant from the Simons Foundation (SFI-MPS-NFS-00006741-12, P.T.) in the Simons Collaboration on New Frontiers in Superconductivity. 
This work was supported by the Research Council of Finland under project number 374169 and is part of the Finnish Centre of Excellence in Quantum Materials (QMAT).  This work was supported in part by a grant of access to OpenAI models through the ChatGPT for Academic Researchers program. We acknowledge the computational resources
provided by the Aalto Science-IT project. The Flatiron Institute is a branch of the Simons Foundation.

\bibliographystyle{apsrev4-1}
\bibliography{article}

\clearpage
\onecolumngrid
\pagenumbering{arabic}

\begin{center}
    \Large\textbf{Supplemental Material}
\end{center}

\let\addcontentsline\origaddcontentsline
\addtocontents{toc}{\protect\setcounter{tocdepth}{2}}
\tableofcontents

\clearpage

\setcounter{section}{0}
\setcounter{subsection}{0}
\setcounter{equation}{0}
\setcounter{figure}{0}
\setcounter{table}{0}
\setcounter{secnumdepth}{2}

\renewcommand{\thesection}{S\arabic{section}}
\renewcommand{\thesubsection}{\thesection.\arabic{subsection}}
\renewcommand{\thesubsubsection}{\thesubsection.\arabic{subsubsection}}

\renewcommand{\theequation}{S\arabic{equation}}
\renewcommand{\thefigure}{S\arabic{figure}}
\renewcommand{\thetable}{S\arabic{table}}

\section{Mean-field model and methods}
{\label{appendix: model}}

Our model mean-field multiorbital Hamiltonian is 
\begin{equation}
\begin{aligned}\mathrm{H}=\sum_\sigma\sum_{i\alpha,j\beta}(t_{i\alpha,j\beta}^\sigma-\mu\delta_{i\alpha,j\beta})c_{i\alpha\sigma}^\dagger c_{j\beta\sigma}+U\sum_{i\alpha}c_{i\alpha\uparrow}^\dagger c_{i\alpha\downarrow}^\dagger c_{i\alpha\downarrow}c_{i\alpha\uparrow},\end{aligned}
\end{equation}
where ${c}_{i\alpha\sigma}^\dagger$ (${c}_{i\alpha\sigma}$) creates (annihilates) a fermion with spin $\sigma$ on the orbital $\alpha$ of the unit cell $i$, while the particle number is controlled by the chemical potential $\mu$. The hopping amplitude from site $j\beta$ to $i\alpha$ is $t^\sigma_{i\alpha,j\beta}$ and $U$ is the on-site interaction strength. Under the mean-field approximation $U\sum_{i\alpha}c_{i\alpha\uparrow}^\dagger c_{i\alpha\downarrow}^\dagger c_{i\alpha\downarrow}c_{i\alpha\uparrow}\approx \Delta_{i\alpha}c_{i\alpha\uparrow}^\dagger c_{i\alpha\downarrow}^\dagger+\mathrm{H.c.}-|\Delta_{i\alpha}|^2/U$, where $\Delta_{i\alpha}=U\langle c_{i\alpha\downarrow} c_{i\alpha\uparrow} \rangle$ are the order parameters of the system. In our calculations we assume that the order parameter is uniform in each sublattice,  $\Delta_{i\alpha}=\Delta_\alpha$, namely it may depend on the orbital index $\alpha$ but is the same in each unit cell $i$.

Within linear response theory, the current-current response function obtained from this mean-field Hamiltonian is~\cite{Huhtinen2022}
\begin{align}
    K_{\mu\nu}(\mathbf{q},\omega)=& K_{\mu\nu, \text{dia}} + K_{\mu\nu, \text{para}}(\mathbf{q}, \omega) \label{current current correlator}  \\
    =&-\frac{1}{V} \sum_{\bk,a,b} \frac{n_F(E_{a\mathbf{k}})-n_F(E_{b\mathbf{k}})}{E_{a\mathbf{k}}-E_{b\mathbf{k}}}\braket{\psi_{a\mathbf{k}}}{\partial_\mu\widetilde{H}|_{\bk}}{\psi_{b\mathbf{k}}}\braket{\psi_{b\mathbf{k}}}{\partial_\nu\widetilde{H}|_{\bk}}{\psi_{a\mathbf{k}}}\label{dia current current correlator} \\
    &+\frac{1}{V} \sum_{\mathbf{k},a,b}\frac{n_F(E_{a\mathbf{k}}) - n_F(E_{b\mathbf{k}+\mathbf{q}})}{E_{a\mathbf{k}} - E_{b\mathbf{k}+\mathbf{q}} + \omega + i\eta}\times\label{para1 current current correlator} \\ 
    &\times\braket{\psi_{a\mathbf{k}}}{\partial_\mu\widetilde{H}|_{\bk+\mathbf{q}/2}\gamma^z + \delta_\mu \Delta}{\psi_{b\mathbf{k}+\mathbf{q}}}\braket{\psi_{b\mathbf{k}+\mathbf{q}}}{\partial_\nu\widetilde{H}|_{\bk+\mathbf{q}/2}\gamma^z +\delta_\nu \Delta}{\psi_{a\mathbf{k}}}\label{para2 current current correlator}\\
    &-\frac{N_c}{V}C(\mathbf{q},\omega),\label{C1 current current correlator} \\
    C(\mathbf{q},\omega)=& \frac{1}{U}\sum_\alpha \frac{\delta \Delta_\alpha}{\delta A_\mu} \frac{\delta \Delta^*_\alpha}{\delta A_\nu} + \mathrm{H.c}, \label{C2 current current correlator}
\end{align}
where the line~\eqref{dia current current correlator} is the usual diamagnetic current-current response, lines~\eqref{para1 current current correlator}, \eqref{para2 current current correlator} give the paramagnetic (pair creation) contribution, and \eqref{C1 current current correlator} together with the $\delta \Delta$ terms in \eqref{para2 current current correlator}, which have a nontrivial $\mathbf{q},\omega$ dependence not explicitly written here, gives the collective mode contribution. 
In the above equation, $N_c$ is the number of unit cells, $V$ is the volume of the system, $n_F(E_{a\mathbf{k}})$ is the Fermi-Dirac distribution, and $|\psi_{a\mathbf{k}}\rangle$ and $E_{a\mathbf{k}}$ are the BdG eigenvectors and energies, respectively. The vector potential $\mathbf{A}$ is introduced using the standard Peierls substitution, and $\gamma^z$ denotes the Pauli matrix acting in the Nambu space. For readability, we used $\partial_\mu A|_\bk = \partial A(\bk^{\prime} ) /\partial k^{\prime}_\mu |_{\bk^{\prime} = \bk}$ and $\delta \Delta_\alpha /\delta A_\mu = \delta \Delta_{i\alpha} /\delta A_\mu (\mathbf{r}_{i\alpha},t)|_{\mathbf{A}=\mathbf{0}}$. The diamagnetic part prefactor should be understood as $-\partial_E n_F(E_{\mathbf{k}})$ if $E_{a\mathbf{k}}=E_{b\mathbf{k}}$.
The full linear response derivation is given in Ref.~\cite{Huhtinen2022}, Appendix D, and we use the same notations. As a difference to Ref.~\cite{Huhtinen2022}, here the term $C(\mathbf{q},\omega)$ is evaluated dynamically for each $\omega$ and $\mathbf{q}$ value. Using the static limit $C\delta(\omega)$ would lead to a large overestimation of the branch related to the phase response of the pairing field close to $\omega=2\Delta$ in the isolated flat-band limit. 
Because the order parameters can carry different complex phases on different orbitals, self-consistent evaluation for each value of the vector potential $\mathbf{A}$ is essential in multiorbital models.

In the isolated flat-band limit, it might seem lines~\eqref{para1 current current correlator},\eqref{para2 current current correlator} should give a pole exactly at the flat band pair-breaking energy $\omega=2\Delta_{\rm FB}$. Nevertheless, in Fig.~\ref{fig: lieb band gap}(c) we do not observe such pole because the BdG coherence factors of the diagonal current vertex $\braket{\psi_{a\mathbf{k}}}{\partial_\mu\widetilde{H}|_{\bk+\mathbf{q}/2}\gamma^z}{\psi_{b\mathbf{k}+\mathbf{q}}}\braket{\psi_{b\mathbf{k}+\mathbf{q}}}{\partial_\nu\widetilde{H}|_{\bk+\mathbf{q}/2}\gamma^z}{\psi_{a\mathbf{k}}}$ vanish for two flat band states because the Bogoliubov state at the gap edge is charge-neutral. Instead, in Fig.~\ref{fig: lieb band gap}(c) we find pole just below $\omega=2\Delta_{\rm FB}$ from collective mode effects encoded in the combination of the off-diagonal pairing-field vertex $\delta\Delta$ (in line \eqref{para2 current current correlator}) and $C(\mathbf{q},\omega)$ (in line \eqref{C1 current current correlator}) in $K_{\mu\nu, \text{para}}(\mathbf{q}, \omega)$, where the BdG coherence factors can remain non-zero. These terms also contribute to the low energy pole (Anderson–Bogoliubov phase mode) observed in Fig.~\ref{fig: lieb band gap}(c). The details of the numerical evaluation of $K_{\mu\nu}(\mathbf{q},\omega)$ is discussed in Sec.~\ref{appendix: pair-breakings in fb}.

Plasmons are the zeros of the dielectric function 
\begin{align}
    \varepsilon_d(\mathbf{q},\omega) = 1-v_q\frac{q_\mu q_\nu K_{\mu \nu}(\mathbf{q}, \omega) }{(\omega+i\eta)^2},\label{eq: dielec func}
\end{align}
where $v_q = \frac{2\pi}{|q|}$ is the unscreened bare 2D Coulomb interaction, with a unit background dielectric constant and no gate screening. 
Plasmons result in peaks in the loss function
$-\mathrm{Im}\left[{1}/{\varepsilon_d(\mathbf{q},\omega)}\right]$ broadened by finite $\eta$. Decreasing $\eta$ will reduce the broadening by shifting the spectral weight. We approximate the zero-temperature limit by setting $T=10^{-6}$.

\section{The lattice matrices and models in the non-isolated flat-band limit}
\label{appendix: lattice matrices}

\begin{figure}[htbp]
\centering{
\includegraphics[scale=0.3]{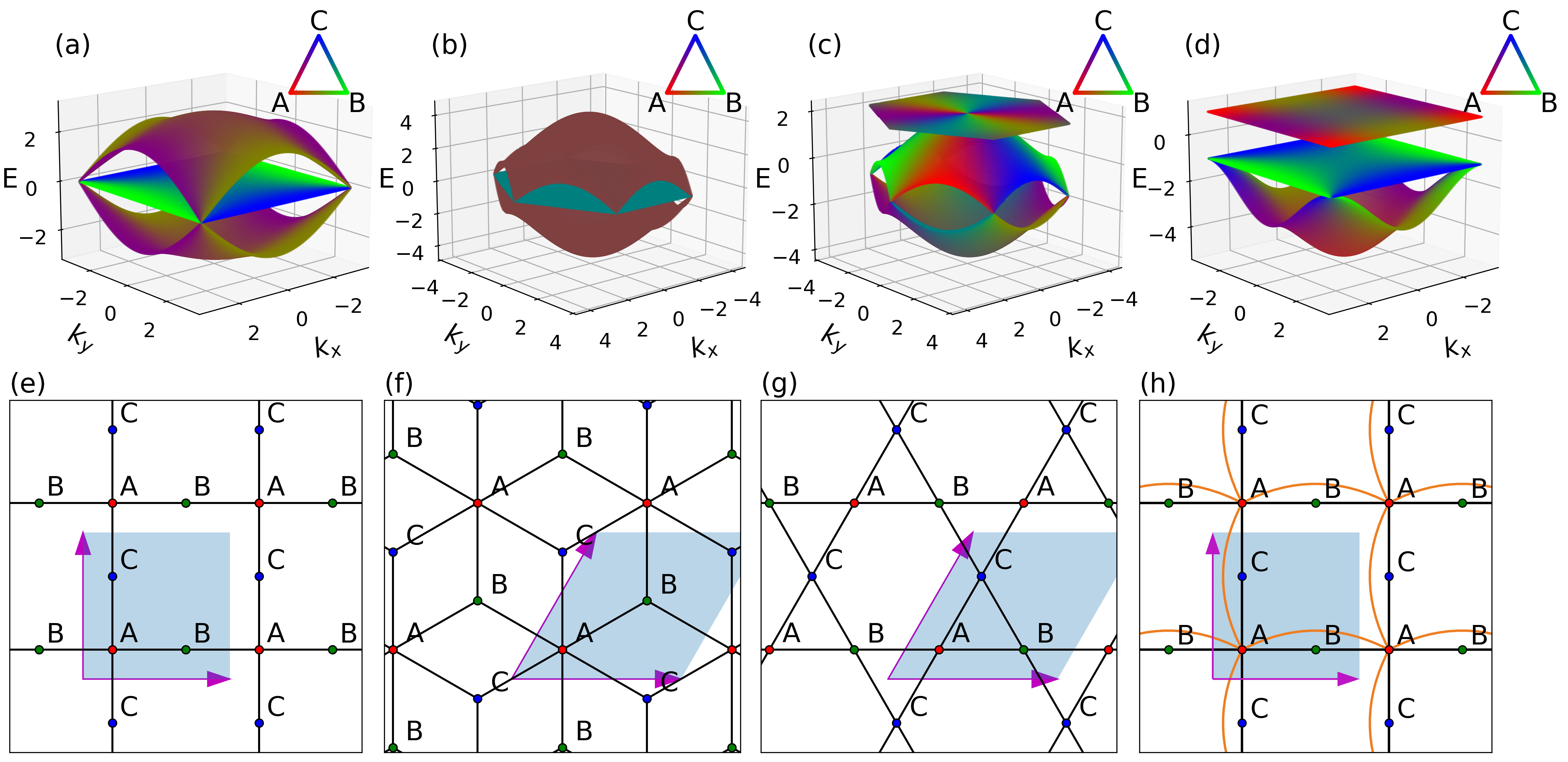}}
\caption{The single-particle bands and real-space lattice structure for (\textbf{a},\textbf{e}) Lieb, (\textbf{b},\textbf{f}) dice, (\textbf{c},\textbf{g}) kagome, and (\textbf{d},\textbf{h}) Tasaki lattices. The color coding refers to the orbitals. In Tasaki, the solid orange line marks the corner-to-corner hopping amplitude $s_2$.}
\label{fig: ns lattice structures}
\end{figure}

In this section we provide the details of the lattice models in the non-isolated flat-band limit considered in the main text. The kinetic Hamiltonians $H_0$ of the Lieb, dice, kagome, and Tasaki lattices are
\begin{align}
    H_{0,\mathrm{Lieb}}&= -2\begin{pmatrix}
        0&\cos\frac{k_x}{2}& \cos\frac{k_y}{2} \\
        \cos\frac{k_x}{2} & 0 & 0 \\
        \cos\frac{k_y}{2} & 0 &0
    \end{pmatrix},\label{lieb 0matrix} \\
    H_{0,\mathrm{dice}}&= -\begin{pmatrix}
        0&f^*(\mathbf{k})& g^*(\mathbf{k}) \\
        f(\mathbf{k}) & 0 & 0 \\
        g(\mathbf{k}) & 0 &0
    \end{pmatrix},\label{dice 0matrix} \\
    H_{0,\mathrm{kagome}}&= -2\begin{pmatrix}
        0&\cos(k_1)& \cos(k_2) \\
        \cos(k_1) & 0 & \cos(k_3) \\
        \cos(k_2) & \cos(k_3) &0
    \end{pmatrix},\label{kagome 0matrix} \\
    H_{0,\mathrm{Tasaki}}&= -\begin{pmatrix}
        1+\cos(k_x)+ \cos(k_y)&2\cos\frac{k_x}{2}& 2\cos\frac{k_y}{2} \\
        2\cos\frac{k_x}{2} & 1 & 0 \\
        2\cos\frac{k_y}{2} & 0 &1
    \end{pmatrix}\label{tasaki 0matrix}.
\end{align}
Here, we have set uniform hopping $t=1$ and the lattice constant $a=1$. The momentum in the first BZ is $\mathbf{k}=(k_x,k_y)^T$. For dice lattice [Eq.~\eqref{dice 0matrix}] we used short-hand notations $f(\mathbf{k}) = 1+e^{ik_1} +e^{ik_2}$, $g(\mathbf{k})=e^{i(k_1 +k_2)}f^*(\mathbf{k})$, and in both of the hexagonal models dice Eq.~\eqref{dice 0matrix} and kagome Eq.~\eqref{kagome 0matrix} $k_i = \mathbf{k}\cdot\mathbf{a}_i$, $\mathbf{a}_1 = (1,0)^T$, $\mathbf{a}_2 = \frac{1}{2}(1,\sqrt{3})^T$, $\mathbf{a}_3 = \frac{1}{2}(-1,\sqrt{3})^T$. In the Tasaki lattice~\eqref{tasaki 0matrix} we choose equal on-site energies $E_0=1$ on all sublattices. The hopping ratio between the corner-to-midpoint hopping $t_1$ and the corner-to-corner hopping amplitude $s_2$ is $t_1/s_2 = 2$. This special case produces the second flat band shown in Fig~\ref{fig: ns lattice structures}(d).

Figure~\ref{fig: ns lattice structures} shows the real-space lattice structures (panels (e-h)) and the single-particle bands (panels (a-d)) of the model lattices studied in the main text.

\begin{figure}[htbp]
\centering{
\includegraphics[scale=0.5]{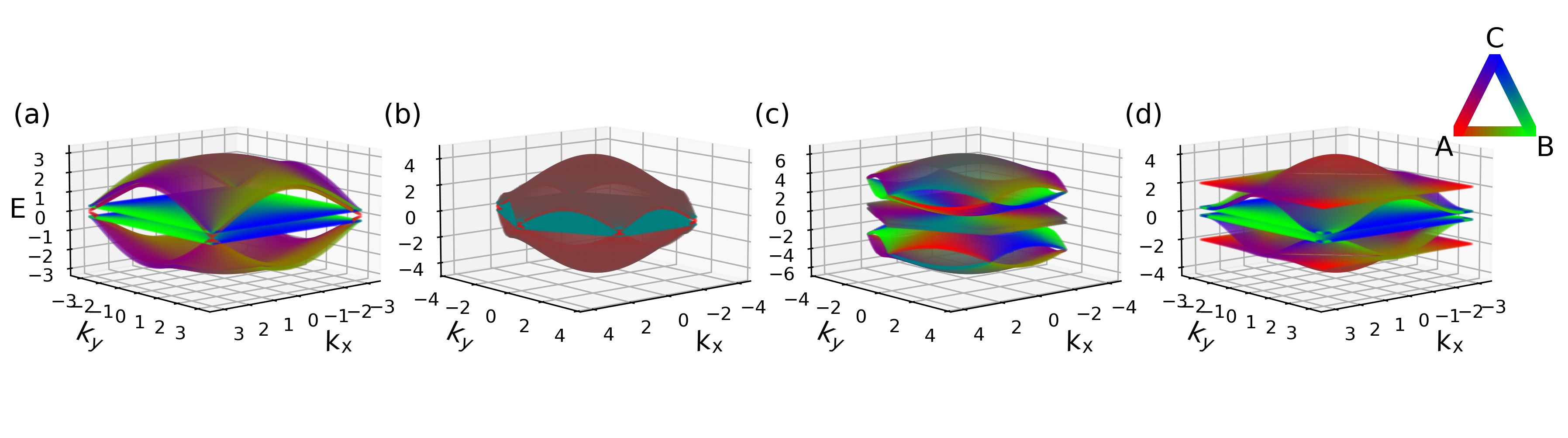}}
\caption{(\textbf{a}) Lieb, (\textbf{b}) dice, (\textbf{c}) kagome, and (\textbf{d}) Tasaki lattice quasiparticle band structures. The color coding refers to the orbitals. In Lieb and dice, the flat-band states are localized in the orbitals $B$ and $C$. Close to the degenerate points, the orbital composition of the inner dispersive bands is shifted towards orbital $A$. In kagome, all the orbitals have the same Brillouin-zone-averaged weight. In the Tasaki lattice flat band $(\mu=-1)$, the states are localized in the $B$ and $C$ orbitals. }
\label{fig: scbands all 3d}
\end{figure}

The quasiparticle band structures along the high-symmetry points are shown in the main text Fig.~\ref{fig: hs bands all}. The respective 3D structures at $q_x=0$ are shown in Fig.~\ref{fig: scbands all 3d}(a-d).

\section{Plasmons supported by quantum geometry}
\label{appendix: pair-breakings in fb}

The plasmons observed in the main text both in the isolated and non-isolated flat band limit are possible only with finite quantum geometry and a superconducting gap. The conventional contribution of $K_{\mu\nu}(\mathbf{q},\omega)$ vanishes in the flat-band limit. Thus a lossless plasmon originates entirely from the geometric contribution of $K_{\mu\nu}(\mathbf{q},\omega)$, associated with the interband matrix elements of the current operator. This applies also to the SFW where the conventional contribution vanishes in the flat band limit~\cite{Peotta2015}, and $\omega_{p,s}^2$ originates entirely from the geometric contribution to the SFW. To support our claims, we show that the finite response required to observe plasmons in the superconducting state follows from the non-trivial quantum geometry.

We numerically evaluate $K_{\mu\nu}(\mathbf{q},\omega)$ in terms of the effective action $S_{\rm eff}(\mathbf{q},\Delta,\mu)$. Here we fix the chemical potential $\mu$ instead of the particle number density, i.e. ignore the dependence on $\mu$. We use short-hand notation $p=(\mathbf{q},\omega)$ and calculate the current-current response function using a chain rule to the function $S_{\rm eff}(\mathbf{q},\Delta)$ to obtain
\begin{align}
    V K_{\mu\nu}(p)
&=
\left.
\frac{\partial^2 S_{\rm eff}}
     {\partial q_\mu(-p)\,\partial q_\nu(p)}
\right|_{\mathbf q=\mathbf 0} 
- \mathbf f_\mu^T(p) \partial^2_\Delta S_{\rm eff} \mathbf f_\nu(p)|_{\mathbf q=\mathbf 0}\label{effective action 1st line} \\
&= \left.
\frac{\partial^2 S_{\rm eff}}
     {\partial q_\mu(-p)\,\partial q_\nu(p)}
\right|_{\mathbf q=\mathbf 0} 
- \mathbf b_\mu^T(p) [\partial^2_\Delta S_{\rm eff}]^{-1} \mathbf b_\nu(p)|_{\mathbf q=\mathbf 0}\label{effective action 2nd line} \\
\mathbf f_\nu(p)&=
\frac{\mathrm d\boldsymbol{\Delta}(p)}{\mathrm d q_\nu(p)} = -[\partial^2_\Delta S_{\rm eff}]^{-1} \mathbf b_\nu(p), \\
\mathbf b_\nu(p)&= 
\frac{\partial^2 S_{\rm eff}}
     {\partial\boldsymbol{\Delta}(-p)\,\partial q_\nu(p)}, \\
\partial^2_\Delta S_{\rm eff} &= \frac{\partial^2 S_{\rm eff}}
     {\partial\boldsymbol{\Delta}(-p)\,
      \partial\boldsymbol{\Delta}(p)},\label{effective action DD} \\
\boldsymbol{\Delta}(p)&=
\bigl(\Delta_1^R(p),\ldots,\Delta_n^R(p),
      \Delta_1^I(p),\ldots,\Delta_n^I(p)\bigr)^T.
\end{align}
This approach follows closely from the ones in Refs.~\cite{Huhtinen2022},~\cite{Lamponen2025}; the main difference is that for us, we use the effective action $S_{\rm eff}(\mathbf{q},\Delta)$ at finite $\mathbf{q}$ and $\omega$ instead of the static grand potential. In addition, all orbital phases are allowed to fluctuate at $\mathbf{q}\neq 0$. The details of the static approach are given in Ref.~\cite{Huhtinen2022} Appendix A, and in Ref.~\cite{Lamponen2025} Appendix F. At $(\mathbf{q},\omega)=(\mathbf{0},0)$, we recover the static version shown in Ref.~\cite{Lamponen2025}. Evaluating the current-current response function from the effective action Eq.~\eqref{effective action 2nd line} using the partial derivatives is numerically convenient.

The main contribution to $\omega_{p,c}^2$ observed in the main text comes from the first term of Eq.~\eqref{effective action 1st line}:
\begin{align}
    \frac{1}{V}
\left.
\frac{\partial^2 S_{\rm eff}}
     {\partial q_\mu(-p)\,\partial q_\nu(p)}
\right|_{\mathbf q=\mathbf 0} 
=& K_{\mu\nu,\mathrm{dia}}+K_{\mu\nu,\mathrm{para}}(p)\label{diagonal ccrf}\\
=&-\frac{1}{V} \sum_{\bk,a,b} \frac{n_F(E_{a\mathbf{k}})-n_F(E_{b\mathbf{k}})}{E_{a\mathbf{k}}-E_{b\mathbf{k}}}\braket{\psi_{a\mathbf{k}}}{\partial_\mu\widetilde{H}|_{\bk}}{\psi_{b\mathbf{k}}}\braket{\psi_{b\mathbf{k}}}{\partial_\nu\widetilde{H}|_{\bk}}{\psi_{a\mathbf{k}}}\label{diagonal dia} \\
    &+\frac{1}{V} \sum_{\mathbf{k},a,b}\frac{n_F(E_{a\mathbf{k}}) - n_F(E_{b\mathbf{k}+\mathbf{q}})}{E_{a\mathbf{k}} - E_{b\mathbf{k}+\mathbf{q}} + \omega + i\eta} 
    \braket{\psi_{a\mathbf{k}}}{\partial_\mu\widetilde{H}|_{\bk+\mathbf{q}/2}\gamma^z}{\psi_{b\mathbf{k}+\mathbf{q}}}\braket{\psi_{b\mathbf{k}+\mathbf{q}}}{\partial_\nu\widetilde{H}|_{\bk+\mathbf{q}/2}\gamma^z}{\psi_{a\mathbf{k}}}.\label{diagonal para} 
\end{align}
The BdG eigenstates entering Eq.~\eqref{diagonal ccrf} can be written in terms of the Bloch functions $|m_{\mathbf{k}}\rangle_\sigma$: 
\begin{align}
    \ket{\psi_{a\mathbf{k}}} = \sum_{m=1}^n (w_{+,am}\ket{+} \otimes \ket{m_\mathbf{k}}_\uparrow + w_{-,am}\ket{-} \otimes \ket{m^*_{-\mathbf{k}}}_\downarrow), \label{bloch composition}
\end{align}
where $\ket{m_\mathbf{k}}_\uparrow$ $(\ket{m^*_{-\mathbf{k}}}_\downarrow)$ is the eigenvector of $H_{\mathbf{k}}^\uparrow$ $((H_{-\mathbf{k}}^\downarrow)^*)$ with eigenvalue $\varepsilon_{\uparrow,m,\mathbf{k}}$ $(\varepsilon_{\downarrow,m,-\mathbf{k}})$, and $\ket{\pm}$ are the eigenvectors of $\sigma_z$ with eigenvalues $\pm 1$. The geometric contribution reflects the geometric properties of the Bloch functions and is a fully multiband
component that can be nonzero on flat bands. Then the diamagnetic part~\eqref{diagonal dia} is
\begin{align}
    K_{\mu\nu,\mathrm{dia}} = -\frac{1}{V}\sum_{\mathbf{k},\sigma\sigma'=\pm 1} \sum_{n,m,l,s}\sigma\sigma'C_{ls}^{nm,\sigma\sigma'}(\mathbf{k}) [j_\mu^\sigma(\mathbf{k})]_{nm}[j_\nu^{\sigma'}(\mathbf{k})]_{ls},\label{dia bloch diag}
\end{align}
and the paramagnetic part~\eqref{diagonal para} is
\begin{align}
    K_{\mu\nu,\mathrm{para}}(p) = \frac{1}{V}\sum_{\mathbf{k},\sigma\sigma'=\pm 1} \sum_{n,m,l,s} C_{ls}^{nm,\sigma\sigma'}(\mathbf{k}; \mathbf{k}-\mathbf{q}/2, \mathbf{k}+\mathbf{q}/2;\omega) [j_\mu^\sigma(\mathbf{k})]_{nm}[j_\nu^{\sigma'}(\mathbf{k})]_{ls},\label{para bloch diag}
\end{align}
where 
\begin{align}
C_{ls}^{nm,\sigma\sigma'}(\mathbf{k})&= \sum_{ab}\frac{n_{F}(E_{a\bk })-n_{F}(E_{b\bk})}{E_{a\bk }-E_{b\bk }}w_{\sigma,an\bk}^{*}w_{\sigma,bm\bk}w_{\sigma',bl\bk}^{*}w_{\sigma',as\bk},\\
C_{ls}^{nm,\sigma\sigma'}(\mathbf{k}; \mathbf{Q},\mathbf{Q'};\omega)&=\sum_{ab}\frac{n_{F}(E_{a\bk })-n_{F}(E_{b\bk+\mathbf{q}})}{E_{a\bk }-E_{b\bk+\mathbf{q} } + \omega + i\eta}\times \\
&\times\langle\psi_{a\mathbf{Q}}|\sigma,n_{\mathbf{k},\sigma}\rangle\langle\sigma,m_{\mathbf{k},\sigma}|\psi_{b\mathbf{Q}^{\prime}}\rangle\langle\psi_{b\mathbf{Q}^{\prime}}|\sigma^{\prime},l_{\mathbf{k},\sigma^{\prime}}\rangle\langle\sigma^{\prime},s_{\mathbf{k},\sigma^{\prime}}|\psi_{a\mathbf{Q}}\rangle,\\
[j_{\mu}^{\sigma}(\bk)]_{nm}&=\langle n_{\bk\sigma}|\partial_{k_{\mu}}H_{\bk}^{\sigma}|m_{\bk\sigma}\rangle\\
&=\delta_{nm}\partial_{{\mu}}\varepsilon_{\bk,n,\sigma}+(\varepsilon_{\bk,n,\sigma}-\varepsilon_{\bk,m,\sigma})\langle\partial_{{\mu}}n_{\bk\sigma}|m_{\bk\sigma}\rangle.
\end{align}
Combining Eq.~\eqref{dia bloch diag} and Eq.~\eqref{para bloch diag}, we rewrite the Eq.~\eqref{diagonal ccrf}
\begin{align}
    \frac{1}{V}
\left.
\frac{\partial^2 S_{\rm eff}}
     {\partial q_\mu(-p)\,\partial q_\nu(p)}
\right|_{\mathbf q=\mathbf 0} 
=&\frac{1}{V} \sum_{\mathbf{k},\sigma\sigma'=\pm 1} \sum_{n, m, l, s} C_{ls}^{nm,\sigma\sigma'} [j_\mu^\sigma(\mathbf{k})]_{nm}[j_\nu^{\sigma'}(\mathbf{k})]_{ls},\label{diagonal ccrf combined}
\end{align}
where $C_{ls}^{nm,\sigma\sigma'} = -\sigma\sigma'C_{ls}^{nm,\sigma\sigma'}(\mathbf{k}) + C_{ls}^{nm,\sigma\sigma'}(\mathbf{k};\mathbf{Q},\mathbf{Q'};\omega)$.  

The conventional contribution of Eq.~\eqref{diagonal ccrf combined} is obtained by setting $n=m$ and $l=s$. The geometric contribution of Eq.~\eqref{diagonal ccrf combined} is
\begin{align}
    \frac{1}{V}
\left.
\frac{\partial^2 S_{\rm eff}}
     {\partial q_\mu(-p)\,\partial q_\nu(p)}
\right|_{\mathbf q=\mathbf 0} 
=& \frac{1}{V} \sum_{\mathbf{k},\sigma\sigma'} \sum_{n\neq m, l \neq s}C_{ls}^{nm,\sigma\sigma'}(\varepsilon^\sigma_{n\mathbf{k}}-\varepsilon^\sigma_{m\mathbf{k}})(\varepsilon^{\sigma'}_{l\mathbf{k}}-\varepsilon^{\sigma'}_{s\mathbf{k}})\bra{\partial_\mu n_{\mathbf{k}\sigma}}m_{\mathbf{k}\sigma}\rangle \bra{\partial_\nu l_{\mathbf{k}\sigma'}}s_{\mathbf{k}\sigma'}\rangle \\
&+\sum_{n=m,l\neq s} C_{ls}^{nn,\sigma\sigma'} \partial_\mu \varepsilon_{n\mathbf{k}}^\sigma (\varepsilon^{\sigma'}_{l\mathbf{k}}-\varepsilon^{\sigma'}_{s\mathbf{k}}) \bra{\partial_\nu l_{\mathbf{k}\sigma'}}s_{\mathbf{k}\sigma'}\rangle \\
&+\sum_{n\neq m,l = s} C_{ll}^{nm,\sigma\sigma'} (\varepsilon^\sigma_{n\mathbf{k}}-\varepsilon^\sigma_{m\mathbf{k}}) \bra{\partial_\mu n_{\mathbf{k}\sigma}}m_{\mathbf{k}\sigma}\rangle \partial_\nu \varepsilon_{l\mathbf{k}}^{\sigma'}.
\label{eq: plasmons and quantum geometry}
\end{align}
The geometric contribution has interband matrix elements, and the system has non-trivial quantum geometry. If the system has a non-trivial quantum geometry, then the plasmon can have a geometric origin.

In the main text, in Fig.~\ref{fig: 1st loss} (b) and Fig.~\ref{fig: lieb band gap}(b), we observed a plasmon branch near the flat-band pair-breaking energy in the isolated flat-band Lieb lattice. The branch results from the phase response of the pairing field, and the main contribution is from  $[\partial_\Delta^2 S_{\rm eff}]^{-1}$~\eqref{effective action DD}. The equilibrium state Hessian reads
\begin{align}
    \partial_\Delta^2 S_{\rm eff} =  \frac{2N_c}{|U|}\delta_{ij} + [S(p)]_{ij},
\end{align}
where $i,j$ correspond to the gap components and $R$ and $I$ refers to the real and imaginary parts, respectively; $i,j \in (\Delta_\alpha^R, \Delta_B^R, \Delta_C^R, \Delta_A^I, \Delta_B^I, \Delta_C^I)$. 
Now let us consider the term $[S(p)]_{ij}$
\begin{align}
     [S(p)]_{ij} = \sum_{\mathbf{k},ab}\frac{n_{F}(E_{a\bk })-n_{F}(E_{b\bk+\mathbf{q}})}{E_{a\bk }-E_{b\bk+\mathbf{q} } + \omega + i\eta}\braket{\psi_{a\mathbf{k}}}{\partial_i H_{\rm BdG}(\mathbf{k})}{\psi_{b\mathbf{k}+\mathbf{q}}}\braket{\psi_{b\mathbf{k}+\mathbf{q}}}{\partial_j H_{\rm BdG}(\mathbf{k})}{\psi_{a\mathbf{k}}}, \label{sp ij scalar}
\end{align}
where 
\begin{equation}
\begin{aligned}&\partial_{\Delta_i^R}H_{\mathrm{BdG}}(\bk)=\begin{pmatrix}0&\delta\Delta_i\\(\delta\Delta_i)^\dagger&0\end{pmatrix},\\&\partial_{\Delta_i^I}H_{\mathrm{BdG}}(\bk)=\begin{pmatrix}0&i\delta\Delta_i\\-i(\delta\Delta_i)^\dagger&0\end{pmatrix}.
\end{aligned}
\end{equation}
Here we have defined $\delta\Delta_i = \partial_{\Delta_i^R}\Delta$ and with our on-site interaction $[\delta\Delta_\alpha]_{\alpha\alpha}=1$. For analytical progress, let us consider a special case where we restrict both band indices to the flat bands, $m=n=\bar{m}$. In addition, as a simple example we consider an opposite-phase rotation on orbitals $B$ and $C$, so that $
\Delta_B=\Delta_{\bar{m}} e^{i\vartheta}$ and $
\Delta_C=\Delta_{\bar{m}} e^{-i\vartheta}
$. The variation from the pairing element is then $i\Delta_{\bar{m}}(\delta \Delta_B - \delta \Delta_C)$. Here, we keep $\Delta_A$ fixed. We write the BdG eigenstates entering Eq.~\eqref{sp ij scalar} in terms of the Bloch functions using Eq.~\eqref{bloch composition}
\begin{align}
    S(p) = |\Delta_{\bar{m}}|^2\sum_\mathbf{k} \left(\frac{n_F(-E_{\bar{m}})-n_F(E_{\bar{m}})}{-2|\Delta_{\bar{m}}|+\omega +i\eta} + \frac{n_F(E_{\bar{m}})-n_F(-E_{\bar{m}})}{2|\Delta_{\bar{m}}|+\omega +i\eta}\right) |\bra{\bar{m}_{\mathbf{k}-\mathbf{q}/2}} (\delta \Delta_B - \delta \Delta_C)| \bar{m}_{\mathbf{k}+\mathbf{q}/2} \rangle|^2.
\end{align}
Here, we have used the fact that flat-band energies are independent of $\mathbf{q}$ and $\mathbf{k}$, and $\pm E_{\bar{m}}=\pm|\Delta_{\bar{m}}|$. Next we evaluate the overlap matrices. Expanding the Bloch functions up to second order in $\mathbf{q}$ gives a geometric contribution involving the interband Berry connections at $T=0$:
\begin{align}
     S(p) = \sum_\mathbf{k} \frac{4|\Delta_{\bar{m}}|^3}{-4|\Delta_{\bar{m}}|^2+(\omega +i\eta)^2} \left((\delta\Delta_{BC}^{\bar{m}\bar{m}})^2+q_\mu q_\nu\Big(g_{\mu\nu}^{\bar{m}n}(\bk) - \frac{1}{2}(\partial_\mu \delta\Delta_{BC}^{\bar{m}\bar{m}}(\bk))( \partial_\nu \delta\Delta_{BC}^{\bar{m}\bar{m}}(\bk) )\Big)\right),\label{eq: plasmons at isolated FB pair breaking and quantum geometry}
\end{align}
where $\delta\Delta_{BC}^{\bar{m}\bar{m}}(\bk)=\braket{\bar{m}_\bk}{\delta\Delta_B}{\bar{m}_\bk}-\braket{\bar{m}_\bk}{\delta\Delta_C}{\bar{m}_\bk}$.
Thus the system carries a finite spectral weight with quantum metric
\begin{align}
    g_{\mu\nu}^{\bar{m}n}(\bk)= \mathrm{Re}\left(\sum_{n\neq \bar{m}}\braket{\partial_\mu \bar{m}_\mathbf{k}}{n_\mathbf{k}\rangle\langle n_\mathbf{k}}{\partial_\nu\bar{m}_\mathbf{k}}\right).
\end{align}
Since $n\neq \bar{m}$ and both BdG flat bands of the Lieb lattice were assigned to $\bar{m}$, $n$ must correspond to one of the dispersive bands. That is, with non-trivial quantum geometry, the flat bands can couple to the remote bands and induce finite weight to the system.  Note that the inverse Hessian $[\partial_\Delta^2 S_{\rm eff}]^{-1}$ enters the full current-current response function in Eq.~\eqref{effective action 2nd line}. Thus the plasmon pole from the phase-response is not only from the usual quasiparticle energy denominator $\omega=2\Delta_{\bar{m}}$.

As the gap between the flat and remote bands is increased, the quantum metric is suppressed, and this branch correspondingly loses spectral weight and dims. In the Lieb lattice, the flat-band states are localized on $B$ and $C$ orbitals, but the flat bands have finite pairing on each sublattice. When the pairing on the smaller sublattice, formed by orbital $A$, is reduced with increased $E_{\mathrm{gap}}$, the plasmon branch obtains a flatter geometry and approaches $\omega= 2\Delta$, as shown in Fig.~\ref{fig: lieb evo}.

\begin{figure}[htbp]
    \centering
    \includegraphics[width=0.5\linewidth]{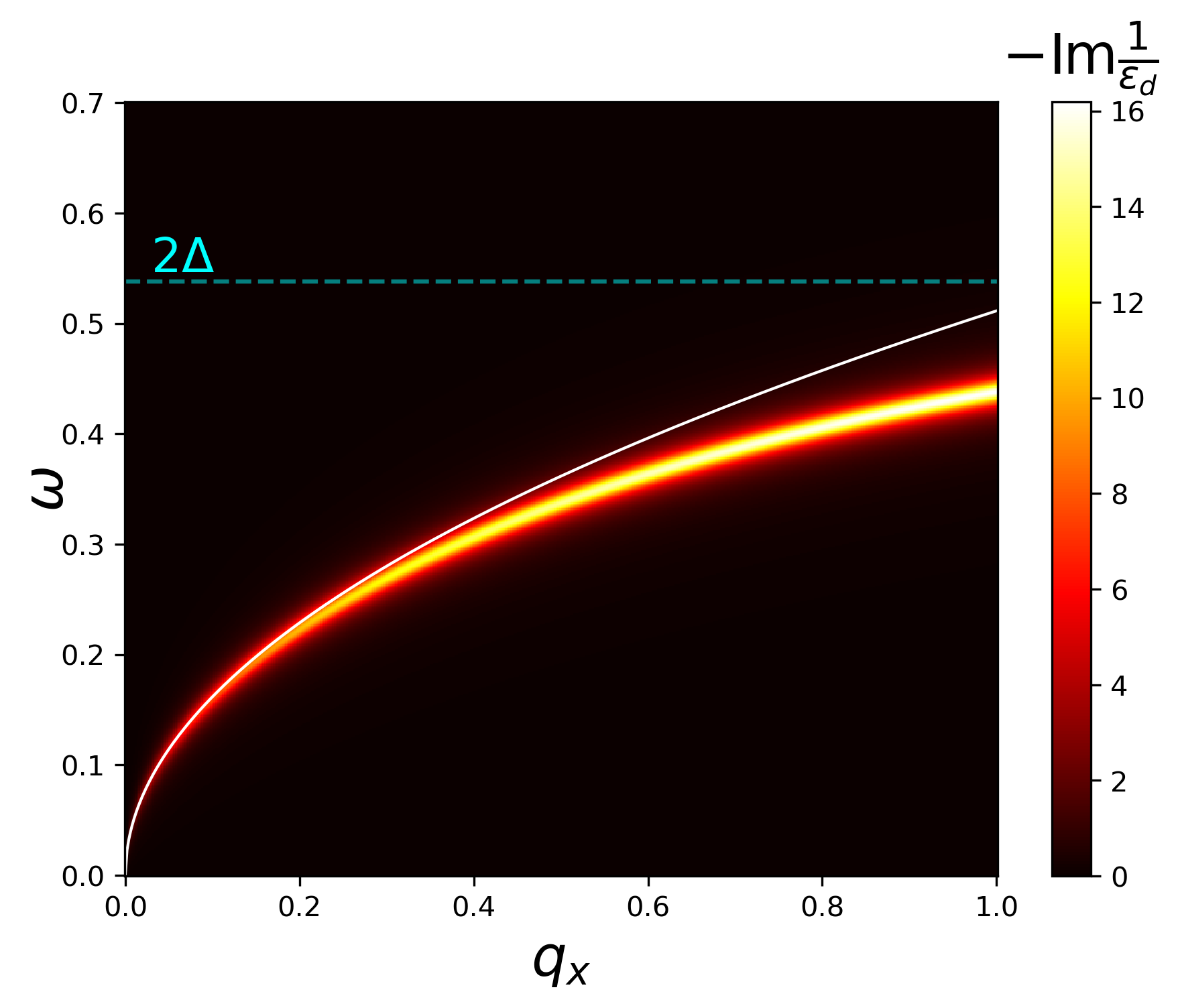}
    \caption{Lieb lattice loss function $-\mathrm{Im}(1/\varepsilon_d)$ with orbital positions corresponding to the minimal quantum metric. The orbital positions are $\delta_A = (0,0)$, $\delta_B = (0.75, -0.25)$, and $\delta_C=(-0.25, 0.75)$, in units of the lattice constant $a$. The parameters $\delta=0.4$, $|U|=1$, $T=0$, and $\mu=0$ are same as in Fig.~\ref{fig: 1st loss}.}
    \label{fig:min qmet}
\end{figure}

Finally, if the orbital phase of the pairing field does not couple to the current, i.e. $\delta_\mu\Delta=0$, there is no spectral weight at $\omega=2\Delta$, and thus no plasmon branch. In addition, the mode disappears for orbital positions corresponding to the minimal
quantum metric; see Fig.~\ref{fig:min qmet}.

\section{Superconducting gap and the pair-breaking continuum edge}
\label{appendix: sc gap and pair breaking}

In this section, we give details of deriving the superconducting gap that defines the pair-breaking continuum edge in the bipartite models. We consider Lieb and dice models in the non-isolated flat-band limit. The superconducting gap defining the pair-breaking continuum limit is the global energy gap minimum over the momentum in the DOS spectrum 
\begin{align}
    \Delta_{\mathrm{DOS}} &= \min_{\mathbf{k},m}| E_{m\mathbf{k}}^{\mathrm{BdG}}| \\
    \omega_{\rm min} &= 2\Delta_{\mathrm{DOS}}.
\end{align}
At finite $\mathbf{q}$, the threshold is $\omega_{\mathrm{min}}(\mathbf q)
=\min_{\mathbf k,a,b}
\left[E_{b,\mathbf k+\mathbf q}-E_{a\mathbf k}\right]$.

Ref.~\cite{Huhtinen2022}, Appendix G-I, used S-matrix bipartite Hamiltonians~\cite{Calugaru2022} to provide a transparent derivation to solve the gap. We denote the two sublattices by $L,\tilde{L}$, and the number of orbitals per unit cell in each sublattice satisfies $N_L > N_{\tilde{L}}$. We assume time-reversal symmetry (TRS) and require uniform pairing in each sublattice: $\Delta_\alpha = \Delta_L$ or $\Delta_\alpha =\Delta_{\tilde{L}}$. In Lieb and dice, the flat-band states are localized on $B$ and $C$ orbitals forming sublattice $L$: $\Delta_L=\Delta_B=\Delta_C$, where $\Delta_B,\Delta_C$ are the pairing amplitudes of the respective orbitals. The orbital $A$ forms the sub-lattice $\tilde{L}$: $\Delta_{\tilde{L}}=\Delta_A$.  In a system with chiral symmetric kinetic Hamiltonian $\Delta_{L},\Delta_{\tilde{L}}>0$ and $\Delta_{L}>\Delta_{\tilde{L}}$~\cite{Huhtinen2022}. This already implies that the minimum energy gap, i.e., the pair-breaking continuum edge, is defined by $\tilde{L}$. In the unitary symmetric BdG Hamiltonian, the positive eigenvalues are
\begin{align}
    E_{m\bk}^{\mathrm{BdG}} = \frac{1}{2} \left[ \pm(\Delta_{\tilde{L}}-\Delta_L) + \sqrt{(\Delta_{\tilde{L}}+\Delta_L)^2 +4\varepsilon_{m\bk}^2} \right] .
\end{align}
In the flat band this gives $E^{\mathrm{BdG}}_{0+,\bk}=\Delta_L$. Thus $E^{\mathrm{Lieb}}_{0+,\bk}=\Delta_B\approx0.28$ and $E^{\mathrm{dice}}_{0+,\bk}=\Delta_B\approx 0.27$, as seen in Fig.~\ref{fig: hs bands all}(a),(b). In both lattices, the single-particle dispersion of the positive energy band has $\mathrm{min}_\bk \varepsilon_{m\bk}=0$, that is, a degenerate point at the Fermi energy.  

The kinetic Hamiltonians have a band-touching point arising from symmetry. Let us consider the band-touching points at high-symmetry momenta $\mathbf{M}$ in Lieb and $\mathbf{K}$ in Dice. The flat bands and band-touching points transform under the representation $X\oplus Y$, where $X, Y$ are the representations induced by $ B, C \in L$ and $A \in\tilde{L}$, respectively. With finite pairing, the bands transforming under irrep $X$ gain energy $\pm\Delta_{L}$. We see this in Fig.~\ref{fig: hs bands all}(a),(b), where the flat bands are shifted away from the Fermi energy and are now at $E_{0,\pm} = \pm \Delta_{L}$. In addition, there are $\mathrm{dim}(Y)$ bands in addition to the flat bands that are degenerate with new quadratic band-touching points. These are the $E_{\pm,2}$ bands, shown in Fig.~\ref{fig: hs bands all}(a),(b). 

For brief comparison, let us consider the quadratic band-touching kagome model shown in Fig.~\ref{fig: hs bands all}(c). The kagome lattice is non-bipartite, and one can not apply the above S-matrix analysis. In the normal state, there is one quadratic band touching to the flat band at the $\Gamma$ point from the upper dispersive band $\varepsilon_{m\bk}=\mu-ak^2$, where $a=\hbar^2 /(2m)$ is the band curvature. In $|U|=1$, the flat band is shifted away from the Fermi surface by $\Delta$ and has a degenerate point with the dispersive BdG band. The band touching at the $\Gamma$ point is quartic as $E_{m\bk}=\pm\sqrt{(\varepsilon_{m\bk}-\mu)^2 + \Delta^2}\approx \Delta + {a^2 k^4}/({2\Delta})$.

\section{Current-current response functions and dielectric functions}
\label{appendix: ccrf s}
   
\begin{figure}[htbp]
    \centering
\includegraphics[width=1\linewidth]{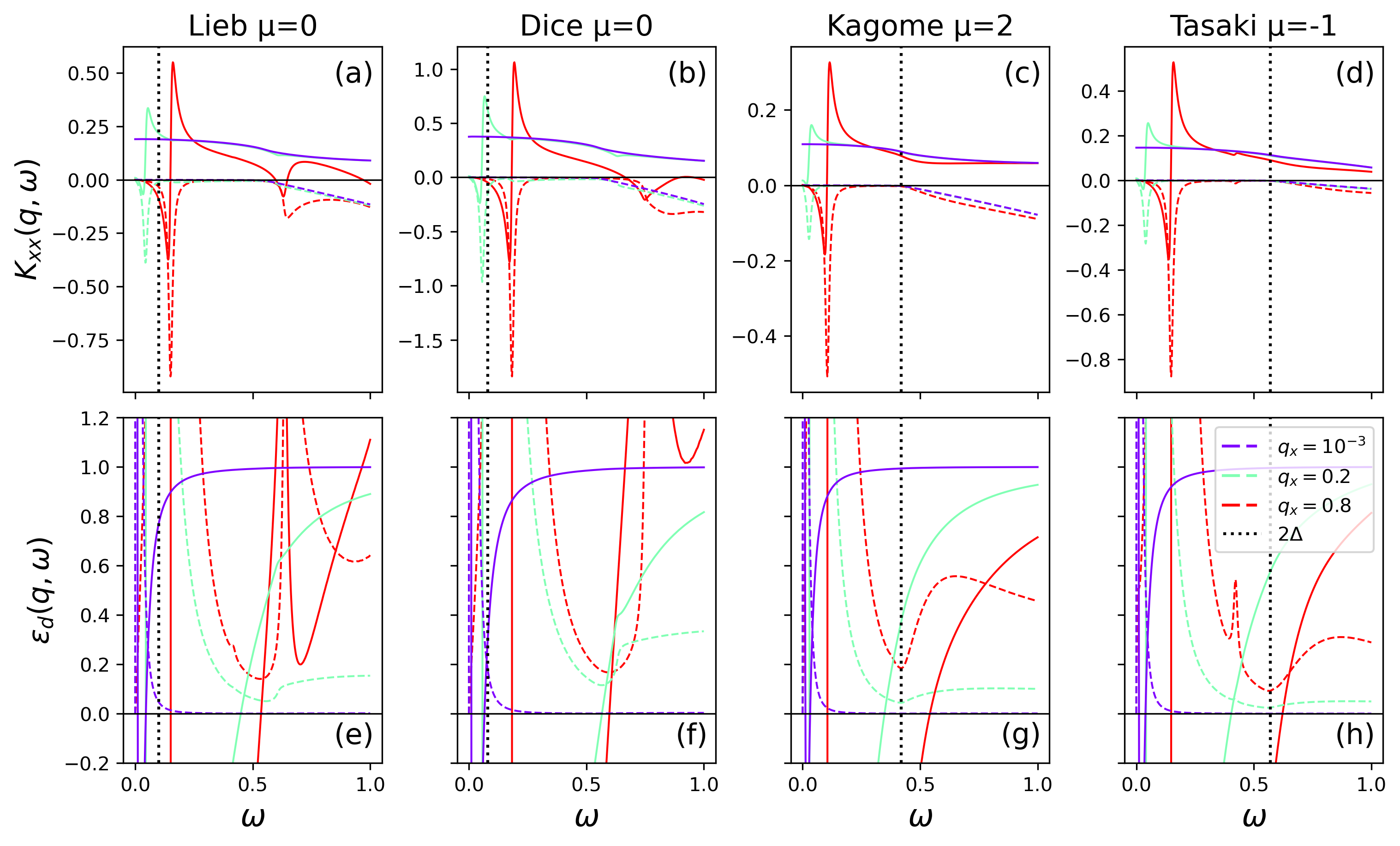}
    \caption{(\textbf{a}-\textbf{d}) Current-current response function $K_{xx}(q,\omega)$ and (\textbf{e}-\textbf{h}) dielectric function $\varepsilon_d(q,\omega)$ in the $x$-direction for Lieb,  dice, kagome, and Tasaki, respectively. 
    The color coding is for the applied $q_x$ value. The solid lines corresponds to the real parts $\mathrm{Re}K_{xx}(q,\omega)$ and $\mathrm{Re}\varepsilon_d(q,\omega)$. The dashed lines show the imaginary parts $\mathrm{Im}K_{xx}(q,\omega)$ and $\mathrm{Im}\varepsilon_d(q,\omega)$. The gray dotted line marks the pair-breaking continuum edge $\omega = 2\Delta$.}
    \label{fig:ccrf all}
\end{figure}

Figure~\ref{fig:ccrf all} shows the current-current response functions $K_{\mu\nu}(\mathbf{q},\omega)$ computed from~\eqref{effective action 2nd line} and the dielectric functions $\varepsilon_d(\mathbf{q},\omega)$~\eqref{eq: dielec func} for Lieb $(\mu=0)$, dice $(\mu=0)$, kagome $(\mu=2)$ and Tasaki lattice $(\mu=-1)$ model. The respective band structures are shown in Fig.~\ref{fig: hs bands all}. The low-frequency peaks in the longitudinal current response $K_{xx}(q,\omega)$, computed without the Coulomb interaction, correspond to the Anderson–Bogoliubov phase mode. It originates from the order parameter phase fluctuation. Including the Coulomb interaction $v_q$ in the dielectric function shifts this mode to the plasmon~\cite{Anderson1963} observed in the loss function spectra in Fig.~\ref{fig: all loss functions}.

For $\omega<2\Delta$, the zeros in the dielectric function correspond to the lossless plasmons. The pair-breaking continuum edge is at $\omega=2\Delta$. Above that, the system starts having losses. For $\omega>2\Delta$, the plasmons become damped.

In the linear band-touching model, in the current-current response functions in Fig.~\ref{fig:ccrf all}(a),(b), the region above the Anderson–Bogoliubov phase mode shows a large dependence with respect to $q_x$. The oscillation results from the underlying bipartite symmetry. The absorption peaks show that the energy for the $E_{1,\pm}$ pair-breaking is not uniform with respect to $q_x$, and increases at higher $q_x$ values when the $E_{1,\pm}$ bands are deformed. The dielectric function in Fig.~\ref{fig:ccrf all}(e),(f) shows that sub-gap plasmons $(\omega<2\Delta)$ are possible only at small $q_x$-values. Inside the pair-breaking continuum $(\omega>2\Delta)$, we find damped plasmons.

In quadratic band-touching models, i.e. kagome and Tasaki lattices, Fig.~\ref{fig:ccrf all}(c),(d), the limit $\mathrm{Im}K_{xx}(q,\omega)\neq0$ at $\omega=2\Delta$ has only a small dependence on $q_x$. The deformation of $E_{1,\pm}$ respect to $q_x$ is small, see Fig.~\ref{fig: hs bands all}. The respective dielectric functions in Fig.~\ref{fig:ccrf all}(g),(h) show lossless plasmons inside $\omega<2\Delta$ and damped plasmons for $\omega>2\Delta$.

\section{Finite temperature}
\label{appendix: finite T}

\begin{figure}[H]
\begin{subfigure}{0.5\textwidth}
\includegraphics[width=0.9\linewidth]{kuvat/fig_T_lieb_fig7.png} 
\caption{Lieb}
\label{fig:subim1}
\end{subfigure}
\begin{subfigure}{0.5\textwidth}
\includegraphics[width=0.9\linewidth]{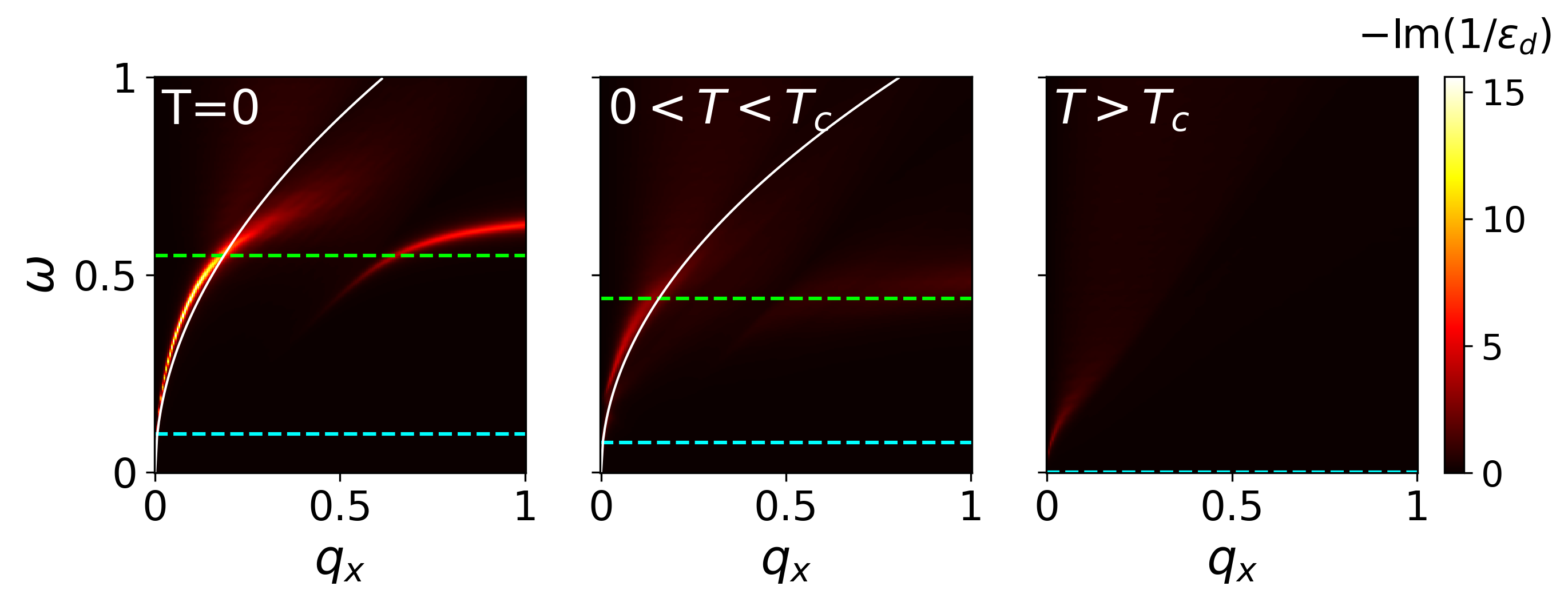}
\caption{Dice}
\label{fig:subim2}
\end{subfigure}
\begin{subfigure}{0.5\textwidth}
\includegraphics[width=0.9\linewidth]{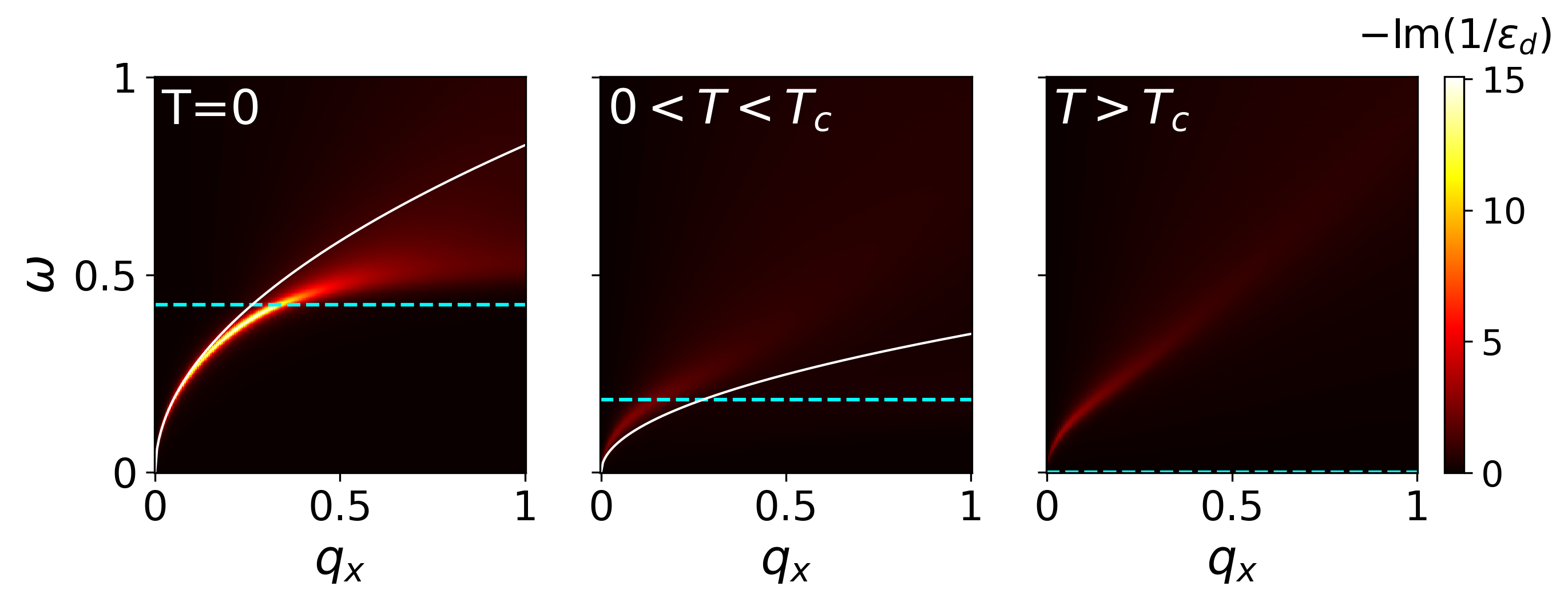}
\caption{Kagome}
\label{fig:subim3}
\end{subfigure}
\begin{subfigure}{0.5\textwidth}
\includegraphics[width=0.9\linewidth]{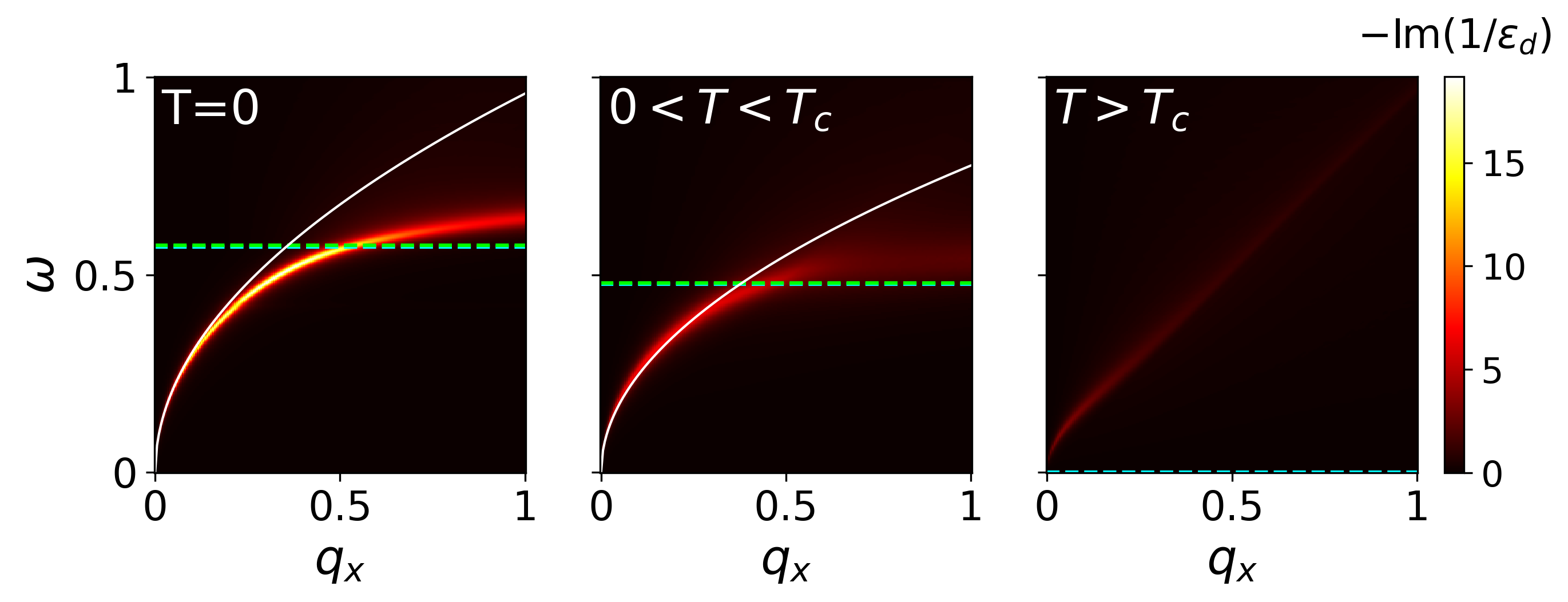}
\caption{Tasaki}
\label{fig:subim4}
\end{subfigure}
\caption{Loss functions at $T=0$, with finite temperature $T=0.1$ inside the SC regime $0<T<T_c$, and in the normal state $T>T_c$ at $T=0.2$. The white curve marks $\omega_{p,s}=\sqrt{2\pi q_x D^s_{xx}}$ and the dashed blue line gives $\omega=2\Delta$. The dashed green line shows the energy gap between the respective flat bands $\omega=2\Delta_{\mathrm{FB}}$.}
\label{fig:T loss funcs}
\end{figure}

In the main text, normal-state solutions on the Lieb lattice were obtained by setting $U=0$ and closing the superconducting gap. Here we instead fix $|U|=1$ but increase the temperature. We consider Lieb $(\mu=0)$, dice $(\mu=0)$, kagome $(\mu=2)$, and Tasaki $(\mu=-1)$ models shown in Fig.~\ref{fig: hs bands all}(a-d). Figure~\ref{fig:T loss funcs} shows the loss functions at zero temperature $(T=0)$, at finite temperature inside SC regime $(0<T<T_c)$, and at normal state $(T>T_c)$. 

At $T=0$, the loss functions are the same as in the main text Fig.~\ref{fig: all loss functions}. As the temperature increases $(0<T<T_c)$, the superconducting gap decreases and the pair-breaking continuum edge is shifted to lower energies. Now both positive-energy quasiparticle states can have finite occupation, and scattering of
thermally excited quasiparticles becomes possible,
producing the damping inside the gap-protected region $\omega<2\Delta$ at large $q_x$. In the normal state $(T>T_c)$, the superconducting gap is closed, and no sub-gap plasmons can exist in flat bands. The thermal excitations cause the observed damping. These are not present if the normal state is obtained by closing the superconducting gap with $U=0$ but keeping $T=0$ like in Fig.~\ref{fig: lieb band gap} (a).

\end{document}